\documentclass[10pt,aps,twocolumn,prb,superscriptaddress,bibnotes,amsmath,amsfonts,floatfix,a4paper]{revtex4-2}
\usepackage{multirow}
\usepackage{graphicx}
\usepackage{verbatim}
\usepackage{booktabs}
\usepackage[pdfusetitle]{hyperref}
\usepackage[dvipsnames]{xcolor}

\begin{document} 
\title{QuanticsKS: A quantics tensor train algorithm for equilibrium and time-dependent density functional theory calculations}
\author{Luochen Kuang}
\affiliation{Institute of Physics, Chinese Academy of Sciences, Beijing 100190, China}
\affiliation{
Department of Mathematics, Faculty of Science, University of Macau, Macau, China}
\author{Jiyu Chen}
\email{chenjiyu@sslab.org.cn}
\affiliation{Institute of Physics, Chinese Academy of Sciences, Beijing 100190, China}
\affiliation{Songshan Lake Materials Laboratory, Dongguan, Guangdong 523808, China}

\date{\today}

\begin{abstract}

We develop QuanticsKS, an efficient algorithm solving the equilibrium and time-dependent Kohn--Sham equations for self-consistent density functional theory (DFT) calculations.
QuanticsKS extends the application of quantics tensor trains and quantics tensor cross interpolation from the compression of correlation functions in lattice models to the adaptive learning of the efficient representation of Kohn--Sham orbitals and Hamiltonians.
Our algorithm reduces orbital storage by more than a factor of 500 in a hydrogen chain with 100 atoms on a grid of over four million points and by a factor of $\sim$15 in monolayer graphene.
The total-energy difference of monolayer graphene is below $10^{-5}$~eV per unit cell, and the estimated orbital infidelities relative to Octopus are of order $10^{-9}$.
For the hydrogen chain on the finest grid, QuanticsKS reaches self-consistency in about one-third of the time required by the dense-grid solver and uses over 90\% less peak memory.
We also simulate an $\mathrm{H}_2$ molecule under weak perturbations, obtaining a linear absorption spectrum with an error of order $10^{-6}$ compared to Octopus and reproducing its high-harmonic generation spectrum under strong driving.
These results motivate extending QuanticsKS to larger supercells and combining the compressed Kohn--Sham orbitals with correlation functions to treat electron correlation beyond standard DFT in equilibrium and real time.
\end{abstract}

\maketitle

\section{Introduction}
\label{sec:intro}
Quantum materials exhibit a wide range of phenomena, such as quantum phase transitions and coupling of multiple quantum orders, while predictive simulations remain challenging.
Density functional theory (DFT) laid the solid foundation for modern electronic-structure calculations by expressing the energy as a functional of the electron density~\cite{hk1964}.
In the Kohn--Sham (KS) formulation, the occupied orbitals determine the density from which the effective potential is updated self-consistently~\cite{ks1965}.
This approach has enabled reliable first-principles simulations of many molecules and materials~\cite{kohn1999}.
However, local and semilocal exchange--correlation approximations can fail in strongly correlated systems~\cite{cohen2008}, and KS calculations remain costly for systems that require large supercells, such as moir\'e materials~\cite{lin2021,das2022,sun2025}.

In simulations of quantum lattice models, tensor networks provide compact representations of many-body wavefunctions and allow calculations directly in compressed form.
Matrix product states (MPSs) can approximate states with limited entanglement using limited bond dimensions~\cite{verstraete2006,schollwock2011}.
The density matrix renormalization group exploits this structure by optimizing the tensors variationally~\cite{schollwock2011}.
In applied mathematics, the corresponding factorization of a multivariate function is called a tensor-train decomposition~\cite{oseledets2011}.

Quantics tensor trains (QTTs) extend this representation to multiscale problems by encoding coordinate indices in binary before applying the tensor-train decomposition~\cite{khoromskij2011}.
On an $N$-point grid, a QTT with maximum bond dimension $r$ stores $O(r^2\log N)$ coefficients.
Quantics tensor cross interpolation (QTCI) constructs a low-rank QTT from adaptively selected entries without forming the full tensor~\cite{ritter2024,nunez2025}.
QTTs provide compact representations of multiscale correlation functions~\cite{shinaoka2023} and have enabled self-consistent nonequilibrium $GW$, fluctuation-exchange, and electron-phonon calculations~\cite{sroda2025,ishida2025,perruchoud2026}.
QTCI has also been applied to self-consistent mean-field calculations of super-moir\'e lattice models with a billion sites~\cite{sun2025}.

Recently, QTT methods have also been applied to the Gross--Pitaevskii equation, demonstrating that the nonlinear dynamics of Bose--Einstein condensates can be simulated on fine spatial grids in compressed form~\cite{chen2026,niedermeier2026,boucomas2025}.

Although previous studies have demonstrated the compressibility of orbitals in atoms and small molecules~\cite{haubenwallner2025,jolly2025,mallaev2026}, solving the KS equations self-consistently in the QTT representation poses additional numerical challenges.
The orbital solver needs to treat multiple electronic orbitals subject to orthogonality constraints from the Pauli exclusion principle.
The long-range Hartree Hamiltonian and the semilocal functionals require additional nontrivial tensor operations.
Furthermore, each self-consistent field (SCF) iteration requires reconstructing the density-dependent terms of the Kohn--Sham Hamiltonian.

In this work, we represent KS orbitals and local fields on real-space (and momentum-space) grids as QTTs and develop a low-rank Riemannian alternating projection (LRRAP) KS eigensolver based on QTT and QTCI~\cite{rakhuba2019}. 
We incorporate the solver into self-consistent DFT calculations and extend the tensor approach to time-dependent DFT (TDDFT) field-driven nonequilibrium simulations~\cite{runge1984}.
We benchmark the equilibrium approach in a periodic 100-atom hydrogen chain and in monolayer graphene.
For graphene, the energy difference from Octopus results is below $10^{-5}$~eV per unit cell, and the estimated orbital infidelities are of order \mbox{$10^{-10}$--$10^{-9}$}.
On the finest grid for the hydrogen chain ($N=2^{22}$), QuanticsKS reaches self-consistency about three times as fast as the independent dense-grid solver and uses over 90\% less peak memory, with a total-energy error of order $10^{-10}$~eV per cell.
For isolated $\mathrm{H}_2$, we benchmark the linear optical response to a weak perturbation and the high-harmonic generation (HHG) spectra under strong driving against Octopus~\cite{marques2003,octopus2020}.
The linear absorption spectrum has an error of order $10^{-6}$ compared to Octopus, and QuanticsKS exhibits significant time efficiency on large 
grids.

The rest of this paper is organized as follows. 
Section~\ref{sec:model} introduces the QTT representation, the QTCI algorithm, and the Hamiltonian.
Section~\ref{sec:ks-solution} describes the algorithm for the (time-dependent) KS equations.
Section~\ref{sec:results} presents the results for a periodic $\mathrm{H}_{100}$ chain, compared with dense-grid calculations, and the results for monolayer graphene and the high-harmonic spectrum of field-driven $\mathrm{H}_2$, benchmarked against Octopus.
Section~\ref{sec:discussion} summarizes the findings and offers an outlook on the future applications and extensions of the method.

\section{QTT representation and operations}
\label{sec:model}

\subsection{QTT wavefunctions}

\begin{figure}[t]
\centering
\includegraphics[width=\linewidth]{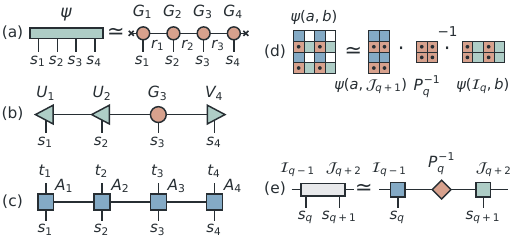}
\caption{QTT representation and tensor cross interpolation. (a) Four bits specify one of $N=16$ grid points. Each $s_q$ selects a matrix from $G_q$. Lines between sites denote sums over bonds of dimension $r_q$. Crosses mark unit end bonds. (b) Mixed canonical form with orthogonality center $G_3$, left-canonical tensors $U_1,U_2$ and right-canonical tensor $V_4$. (c) Each operator tensor $A_q$ carries an input bit $t_q$ and an output bit $s_q$. (d) Matrix cross at $q=2$. Selected columns (blue) and rows (green) intersect at the entries of $P_q$ (dots). (e) Two-site cross with outer bit strings in $\mathcal I_{q-1}$ and $\mathcal J_{q+2}$. The diamond denotes $P_q^{-1}$.}
\label{fig:tt-intro}
\end{figure}

We represent $M$ spatial KS orbitals $\psi_i(j)=\psi_i(x_j)$ on a grid of $N=2^R$ points with spacing $h$. We write $j=\sum_{q=1}^R 2^{q-1}s_q$ with $s_q\in\{0,1\}$, ordering the bits from least to most significant (Fig.~\ref{fig:tt-intro}(a)). In QTT form~\cite{oseledets2011,ritter2024},
\begin{equation}
 \psi_i(j)\simeq G_1^{(i)}(s_1)\cdots G_R^{(i)}(s_R).
 \label{eq:method-qtt}
\end{equation}
For each bit value, $G_q^{(i)}(s_q)$ is an $r_{q-1}\times r_q$ matrix with $r_0=r_R=1$. One QTT stores $2\sum_{q=1}^R r_{q-1}r_q$ coefficients. We distinguish the largest attained bond dimension $\chi=\max_q r_q$ from the imposed cutoff $\chi_{\rm cut}$.

Equation~\eqref{eq:method-qtt} gives the physical orbital values $\psi_i(j)$. On a uniform one-dimensional grid, we store the weighted amplitudes $\sqrt{h}\,\psi_i(j)$ in the QTT. The Euclidean norm of the stored vector then equals the grid norm $\|\psi_i\|_h=(h\sum_{j=0}^{N-1}|\psi_i(j)|^2)^{1/2}$ of the physical orbital.

Note that 
Eq.~\eqref{eq:method-qtt} is invariant under a gauge transformation $G_q\mapsto G_qX$,
$G_{q+1}\mapsto X^{-1}G_{q+1}$. The $p$-centered mixed canonical form has isometric cores on either side of the site $p$. As illustrated in Fig.~\ref{fig:tt-intro}(b), $\sum_{s_q}U_q(s_q)^\dagger U_q(s_q)=I_{r_q}$ for $q<p$ and $\sum_{s_q}V_q(s_q)V_q(s_q)^\dagger=I_{r_{q-1}}$ for $q>p$.

A quantics tensor train operator (QTTO) represents a matrix element as $A_{j\ell}=A_1(s_1,t_1)\cdots A_R(s_R,t_R)$, where $s_q$ and $t_q$ are the output and input bits, respectively (Fig.~\ref{fig:tt-intro}(c))~\cite{chen2026}.

 In the case of a one-dimensional (1D) system, the quantic bits run from fine to coarse scales of the 1D coordinate. For 3D coordinates, as in the graphene example, to separate the spatial and momentum degrees of freedom while keeping length scales contiguous along each axis, we group by three spatial coordinates and then momentum coordinates~\cite{ritter2024,garciaripoll2021} as detailed in Sec.~\ref{subsec:graphene}.

\subsection{QTCI}
\label{subsec:method-qtt}

QTCI constructs a QTT from adaptively chosen samples of a grid function $\psi$~\cite{ritter2024,nunez2025}. At cut $q$, the first $q$ bits index the rows of a matrix $\psi(a,b)$ and the remaining bits index its columns. Its rank is at most $2^{\min(q,R-q)}$. We select $r_q$ rows $\mathcal I_q$ and $r_q$ columns $\mathcal J_{q+1}$ with a nonsingular intersection $P_q=\psi(\mathcal I_q,\mathcal J_{q+1})$. The cross approximation
\begin{equation}
 \psi(a,b)\simeq \psi(a,\mathcal J_{q+1})\,P_q^{-1}\,\psi(\mathcal I_q,b)
 \label{eq:method-matrix-cross}
\end{equation}
reproduces the selected rows and columns exactly (Fig.~\ref{fig:tt-intro}(d))~\cite{nunez2025}.

Sweeps over adjacent sites refine the pivot sets~\cite{nunez2025}. At sites $q,q+1$, we sample both local bits for all combinations of outer strings in $\mathcal I_{q-1}$ and $\mathcal J_{q+2}$ (Fig.~\ref{fig:tt-intro}(e)). The partially rank-revealing LU factorization successively selects the largest remaining entry as the pivot until its magnitude falls below $\varepsilon_{\rm TCI}$. We can also constrain the bond dimension $\le \chi_{\rm cut}$.

\subsection{QTT operations}
\label{subsec:qtt-operations}
Evaluating a QTT at one grid point costs $O(R\chi^2)$. For two QTTs $u$ and $w$, contracting the tensors from left to right gives the grid inner product $\langle u,w\rangle_h=h\sum_{j=0}^{N-1}u^*(j)w(j)$ in $O(R\chi^3)$ operations.

We compare four ways to apply a QTTO $A$ to an orbital $\psi$ (Appendix~\ref{app:operator-actions}, Fig.~\ref{fig:qtt-operator-application}, benchmarked in Appendix~\ref{app:chain-cost}). Direct contraction sums over each input bit, producing bond dimensions $r_q^{(A)}r_q^{(\psi)}$. We then truncate the singular value decomposition (SVD) at each bond according to the local tolerance and $\chi_{\rm cut}$~\cite{oseledets2011}. Zip-up contraction truncates intermediate bonds as it advances from site to site~\cite{stoudenmire2010}. Two-site variational fitting minimizes $\|\phi-A\psi\|_h$ by updating neighboring tensor pairs of a trial QTT $\phi$~\cite{fishman2022}. QTCI can also fit selected entries of $A\psi$, which for a local potential are $v_j\psi(j)$.

\subsection{KS Hamiltonian}
\label{sec:ks-construction}
We use Hartree atomic units ($\hbar=m_e=e=4\pi\epsilon_0=1$) in the equations and report energies in eV, times in fs, field amplitudes in V/\AA{}, intensities in $\mathrm{W/cm^2}$ and lengths in units of the Bohr radius $a_0 \approx 0.53$~\AA. For the spin-unpolarized hydrogen models, we fit the density $\rho_j=\sum_{i=1}^M f_i|\psi_i(j)|^2$ by QTCI. We use integer occupations without smearing. The $M_{\rm occ}=N_{\rm e}/2$ occupied spatial orbitals have filling $f_i=2$ and the rest have $f_i=0$ (Sec.~\ref{subsec:ks-equilibrium}). Occupations remain fixed during propagation, even when absorption reduces the orbital norms.

For an electron density $\rho$ at time $t$, the KS Hamiltonian
$H[\rho,t]$ acts on an orbital $\psi$ at grid point $x_j$ as~\cite{ks1965,runge1984}
\begin{align}
 (H[\rho,t]\psi)(j)
 &= (T\psi)(j)+\bigl(v_j[\rho]+x_j\mathcal E(t)\bigr)\psi(j),\notag\\
 v_j[\rho]&=v_{{\rm ion},j}+v_{{\rm H},j}[\rho]+v_{{\rm xc},j}[\rho],
 \label{eq:ks-grid-hamiltonian}
\end{align}
where $T$ is the kinetic energy operator and $v_j[\rho]$ is the
effective potential comprising the ionic, Hartree, and exchange--correlation
potentials $v_{{\rm ion},j}$, $v_{{\rm H},j}[\rho]$, and
$v_{{\rm xc},j}[\rho]$, respectively. $x_j\mathcal E(t)$
describes the coupling to an electric
field $\mathcal E(t)$. For the periodic $\mathrm{H}_{100}$ chain
and isolated $\mathrm{H}_2$, the fixed nuclei are described by
local soft-Coulomb potentials~\cite{helbig2011}.

\subsubsection{Kinetic energy}

Along one coordinate we approximate the kinetic operator $T=-\tfrac12\nabla^2$ by the second-order central finite difference (FD2), $T_{\rm FD2}=(2I-S_+-S_-)/(2h^2)$. The positive (negative) shift operator $S_\pm$ maps grid point $\ell$ to $\ell\pm1$, with $S_-=S_+^\dagger$.

Adding one requires only a single carry bit, so $S_+$ has an exact QTTO representation with bond dimension two~\cite{chen2026}. At site $q$, binary addition gives $t_q+c_{q-1}=s_q+2c_q$. The incoming carry $c_{q-1}$ indexes the rows and the outgoing carry $c_q$ the columns of
\begin{equation}
 S_{+,q}(s_q,t_q)=\begin{pmatrix} \delta_{s_q,t_q} & 0 \\ \delta_{s_q,1}\delta_{t_q,0} & \delta_{s_q,0}\delta_{t_q,1} \end{pmatrix}.
\end{equation}
Starting with $c_0=1$ and multiplying from the least to the most significant bit gives
\begin{equation}
 (S_+)_{j\ell}=\begin{pmatrix}0&1\end{pmatrix} \left[\prod_{q=1}^{R} S_{+,q}(s_q,t_q)\right]\,\boldsymbol b ,
 \label{eq:kinetic-shift-cores}
\end{equation}
where $\boldsymbol b=(1,1)^{\mathsf T}$ allows the shift from $N-1$ to $0$ on a periodic grid and $\boldsymbol b=(1,0)^{\mathsf T}$ discards the overflow ($c_R=1$) on an open grid. Swapping $s_q$ and $t_q$ at every site yields $S_-$. On a periodic grid, $S_-S_+=I$, so we evaluate the kinetic action as two successive differences,
\begin{equation}
 g=S_+\psi-\psi,\qquad T_{\rm FD2}\psi=\frac{S_-g-g}{2h^2}.
 \label{eq:ks-periodic-kinetic}
\end{equation}
 We use a QR factorization to put the two terms in a common orthonormal basis and subtract them before truncation. For preconditioning and the Green fixed-point step (Sec.~\ref{subsec:ks-equilibrium}), we define the shifted kinetic inverse $\mathcal G_\mu=(T+\mu I)^{-1}$ ($\mu>0$). On a periodic grid with $T=T_{\rm FD2}$, $\mathcal G_\mu$ has an exact QTTO representation with bond dimensions at most four (Appendix~\ref{app:periodic-operators}).

For the isolated $\mathrm{H}_2$ real-time benchmarks we use the same eighth-order central finite-difference (FD8) kinetic operator and zero exterior boundary conditions as Octopus~\cite{marques2003,octopus2020}. We evaluate kinetic energies and bound truncation errors with the positive-definite factorization on the zero-extended grid (Eq.~\eqref{eq:method-fd8-metric}), avoiding cancellation between terms of order $h^{-2}$.

\subsubsection{Ionic potential}

The isolated soft-Coulomb interaction is $w(x)=(1+x^2)^{-1/2}$. We use $W(x)=w(x)$ in an open box. In a periodic cell of length $L=Nh$, we reduce the separation $x$ to $[-L/2,L/2)$ and use the regularized periodic image sum
\begin{equation}
 W(x)=w(x)+\sum_{m=1}^{\infty}
 \left[w(x+mL)+w(x-mL)-\frac{2}{mL}\right].
 \label{eq:ks-periodized-kernel}
\end{equation}
Subtracting the leading contribution $2/(mL)$ of each image pair ensures convergence and fixes the energy reference. We evaluate the sum by the Legendre expansion in Eq.~\eqref{eq:ks-periodized-legendre}.

For nuclei of charges $Z_A$ at positions $X_A$, the attractive potential acting on an electron is
\begin{equation}
 v_{{\rm ion},j}=-\sum_A Z_A W(x_j-X_A).
 \label{eq:ks-ionic}
\end{equation}
For hydrogen, $Z_A=1$. With fixed nuclei we fit $v_{\rm ion}$ once by QTCI, including grid points near the nuclei among the initial pivots. The nuclear repulsion $E_{\rm NN}=\sum_{A<B}Z_AZ_B W(X_A-X_B)$ uses the same kernel as the electronic terms.

\subsubsection{Hartree potential}

We fit the interaction kernel once by QTCI and reuse the convolution QTTO $K$ for every density update,
\begin{equation}
 v_{\rm H}=hK\rho,\qquad K_{j\ell}=W\bigl((j-\ell)h\bigr).
 \label{eq:ks-electrostatic}
\end{equation}
On a periodic grid the kernel QTT represents $W(dh)$ at $d=(j-\ell)\bmod N$. On an open grid we use $d=(j-\ell)\bmod 2N$. 

At site $q$, binary subtraction gives $s_q-t_q-b_{q-1}=d_q-2b_q$. The incoming and outgoing borrows $b_{q-1}$ and $b_q$ index the block rows and columns of $K_q$. Each allowed transition selects the kernel tensor $G_q^{(W)}(d_q)$ for bit $d_q$ of $d$,
\begin{align}
 K_q(0,0)&=K_q(1,1)=\begin{pmatrix} G_q^{(W)}(0) & 0 \\ 0 & G_q^{(W)}(1) \end{pmatrix},\notag\\
 K_q(1,0)&=\begin{pmatrix} G_q^{(W)}(1) & 0 \\ G_q^{(W)}(0) & 0 \end{pmatrix},\quad
 K_q(0,1)=\begin{pmatrix} 0 & G_q^{(W)}(1) \\ 0 & G_q^{(W)}(0) \end{pmatrix}.
 \label{eq:hartree-qtto-cores}
\end{align}
The subtraction starts with $b_0=0$, giving the matrix element
\begin{equation}
 K_{j\ell}=\begin{pmatrix} 1 & 0 \end{pmatrix} K_1(s_1,t_1)\cdots K_R(s_R,t_R)\,\boldsymbol b_W .
 \label{eq:hartree-qtto-product}
\end{equation}
For periodic boundaries, $\boldsymbol b_W=(1,1)^{\mathsf T}$. On an open grid, $b_R$ selects the sign bit $d_{R+1}$ through $\boldsymbol b_W=\bigl(G_{R+1}^{(W)}(0)^{\mathsf T},\,G_{R+1}^{(W)}(1)^{\mathsf T}\bigr)^{\mathsf T}$. 

\subsubsection{Exchange, correlation, and the local potential}

For a spin-unpolarized local-density approximation (LDA), $e_{\rm xc}(\rho)$ is the exchange--correlation energy per unit length, and $v_{{\rm xc},j}=e'_{\rm xc}(\rho_j)$. We use the 1D soft-Coulomb functional~\cite{helbig2011} for the periodic hydrogen chain and for $\mathrm{H}_2$ under a weak perturbation (Appendices~\ref{app:periodic-operators} and~\ref{app:h2-local-phases}). For the hydrogen chain, we interpolate $e_{\rm xc}$ in $\log\rho$ with cubic Hermite polynomials and divide the interpolated slope by $\rho$ to obtain $v_{\rm xc}$. For the $\mathrm{H}_2$ molecule, we evaluate the functional with Libxc~\cite{lehtola2018}. For HHG in $\mathrm{H}_2$ we use spin-unpolarized exact exchange (EXX) and omit correlation. The single doubly occupied spatial orbital then gives $v_{\rm x}=-v_{\rm H}/2$, so the internal local potential reduces to $v_{\rm ion}+v_{\rm H}/2$~\cite{luo2013}.

For a local potential shared by several orbitals, a single QTCI fit gives the diagonal QTTO tensors $A_q^{(v)}(s_q,t_q)=\delta_{s_q,t_q}G_q^{(v)}(s_q)$~\cite{chen2026}. The position operator also has an exact diagonal QTTO representation. A phase kick leaves the orbital bond dimensions unchanged (Appendix~\ref{app:propagator-details}).

Combining these contributions gives the field-free total energy, reported per simulation cell for the periodic chain,
\begin{align}
 E={}&h\sum_{i=1}^{M}f_i\sum_{j=0}^{N-1}\psi_i^*(j)(T\psi_i)(j)+E_{\rm NN}+E_{\rm xc}[\rho]\notag\\
 &+h\sum_{j=0}^{N-1}\rho_j\left(v_{{\rm ion},j}+\tfrac12 v_{{\rm H},j}[\rho]\right).
 \label{eq:ks-grid-energy}
\end{align}
In LDA, $E_{\rm xc}[\rho]=h\sum_j e_{\rm xc}(\rho_j)$.

\section{Solving the Kohn--Sham equations}
\label{sec:ks-solution}

\subsection{Self-consistency in equilibrium}
\label{subsec:ks-equilibrium}

At the $n$-th SCF iteration, we build the field-free Hamiltonian $H_n=H[\rho_n^{\rm in}]=T+v^{(n)}$ from the input density and hold it fixed while updating all $M$ spatial orbitals (Table~\ref{tab:scf-chain-algorithm}). Unoccupied orbitals enlarge the trial subspace, but only the $M_{\rm occ}$ occupied orbitals contribute to $\rho_n^{\rm out}$.

\begin{table}[t]
\caption{One SCF iteration in QTT form.}
\label{tab:scf-chain-algorithm}
\begin{ruledtabular}
\begin{tabular}{@{}r@{\enspace}p{0.91\columnwidth}@{}}
1. & Build $H_n=H[\rho_n^{\rm in}]$ and evaluate the Rayleigh quotient and residual of each incoming orbital (Eq.~\eqref{eq:scf-orbital-residual}).\\
2. & Project the orbitals and their preconditioned residuals $\mathcal G_\mu\mathcal R_i$ (Eq.~\eqref{eq:scf-green-direction}) into the reference orbital's tangent space. Two LRRAP coefficient sweeps give $\widetilde\psi_i$ and $\widetilde\epsilon_i$ (Appendix~\ref{app:lrrap-derivation}).\\
3. & Reconstruct and normalize each $\widetilde\psi_i$ to obtain $\psi_i^{\rm rec}$, then apply the Green fixed-point step with the retained quotient $\widetilde\epsilon_i$ (Eq.~\eqref{eq:scf-green-orbital}).\\
4. & Normalize the updated orbitals and restore their orthogonality if needed. Diagonalize $H_n$ in their span and select the occupied states. After compression for storage, form $\rho_n^{\rm out}$, $E_n$, and $e_n$ from the occupied orbitals.\\
5. & Check the canonical state when convergence criteria are met (Sec.~\ref{subsubsec:scf-verification}).
\end{tabular}
\end{ruledtabular}
\end{table}

\subsubsection{Orbital update at fixed density}

To update the KS orbitals at fixed density, we adapt the LRRAP algorithm of Rakhuba \emph{et al.}~\cite{rakhuba2019} to the QTT/QTCI representation. For each orbital we evaluate the Rayleigh quotient and residual,
\begin{equation}
 \epsilon_i=\frac{\langle\psi_i,H_n\psi_i\rangle_h}{\langle\psi_i,\psi_i\rangle_h},
 \qquad \mathcal R_i=H_n\psi_i-\epsilon_i\psi_i .
 \label{eq:scf-orbital-residual}
\end{equation}

On fine grids, the kinetic eigenvalues of $T_{\rm FD2}$ scale as $O(h^{-2})$, so the raw residual $\mathcal R_i$ is dominated by short-wavelength components. Applying the kinetic preconditioner $\mathcal G_\mu=(T_{\rm FD2}+\mu I)^{-1}$ weights each kinetic mode of energy $\lambda$ by $(\lambda+\mu)^{-1}$, damping high-energy components to $O(1)$ while the positive shift $\mu>0$ keeps the operator bounded at small $\lambda$. Writing $H_n-\epsilon_i I=(T_{\rm FD2}+\mu I)-(\mu+\epsilon_i-v^{(n)})$ also cancels $T_{\rm FD2}$ explicitly, yielding 
\begin{equation}
 \mathcal G_\mu\mathcal R_i=\psi_i-\mathcal G_\mu\big[(\mu+\epsilon_i-v^{(n)})\psi_i\big].
 \label{eq:scf-green-direction}
\end{equation}
We construct $\mathcal G_\mu$ in $O(R)$ operations from the periodic kernel in Eq.~\eqref{eq:scf-exact-green-kernel}~\cite{kazeev2012}. QTCI fits the product in brackets in Eq.~\eqref{eq:scf-green-direction} from pointwise potential evaluations. Contracting $\mathcal G_\mu$ with this product during projection avoids storing a separate QTT for the preconditioned residual.

We choose one reference orbital per iteration, cycling through the $M$ orbitals. First-order variations of its tensors at fixed bond dimensions span the tangent space (Appendix~\ref{app:lrrap-derivation}). We project the orbitals and their preconditioned residuals onto this space, rescale the $2M$ coordinate columns, and use an SVD to obtain $m$ orthonormal directions $d_\alpha$. The dense solver orthogonalizes the corresponding vectors on the full grid instead. We express each trial orbital $\widetilde\psi_i$ as a linear combination of the input orbital $\psi_i$ and the $m$ shared
directions $d_\alpha$,
\begin{equation}
 \widetilde\psi_i=c_i\psi_i+\sum_{\alpha=1}^{m}d_\alpha C_{\alpha i}.
 \label{eq:scf-lrrap-orbital}
\end{equation}
Starting from $c_i=1$ and $C=0$, we optimize the coefficients in two sweeps through $i=1,\ldots,M$ at fixed $d_\alpha$. For each $i$, a small Hermitian eigenproblem minimizes the Rayleigh quotient subject to unit norm and orthogonality to the other current trial orbitals (Appendix~\ref{app:lrrap-derivation}).

We reconstruct each trial orbital from Eq.~\eqref{eq:scf-lrrap-orbital} using a common QR basis. After rounding the resulting QTT in the grid norm subject to $\chi_{\rm cut}$, we normalize it to obtain $\psi_i^{\rm rec}$. A Green fixed-point step~\cite{harrison2004,rakhuba2016} with the Rayleigh quotient $\widetilde\epsilon_i$ from the second sweep yields
\begin{equation}
 y_i=\mathcal G_\mu\big[(\mu+\widetilde\epsilon_i-v^{(n)})
 \psi_i^{\rm rec}\big].
 \label{eq:scf-green-orbital}
\end{equation}
The product in brackets is constructed either by applying QTCI directly to the pointwise product or by two-site variational fitting using a common QTT representation of $v^{(n)}$ for all orbitals. In both cases, we apply $\mathcal G_\mu$ by zip-up contraction. Rewriting $(T_{\rm FD2}+v^{(n)})\psi_i=\epsilon_i\psi_i$ as $\psi_i=\mathcal G_\mu[(\mu+\epsilon_i-v^{(n)})\psi_i]$ shows that any exact eigenorbital is a fixed point of Eq.~\eqref{eq:scf-green-orbital}, with a single shift $\mu>0$ shared across all orbitals. For an approximate orbital $\psi_i^{\rm rec}$, this step smooths short-wavelength rounding errors and moves the orbital outside the single-reference tangent space, enriching the subspace for the subsequent orthogonalization and Rayleigh--Ritz diagonalization.

After normalizing the $y_i$, we form $S_{ij}=\langle y_i,y_j\rangle_h$. If $\|S-I\|_F\ge10^{-8}$ (Algorithm~1 in Appendix~\ref{app:lrrap-derivation}), we apply symmetric (L\"owdin) orthogonalization before diagonalizing $H_n$ in their span. We occupy the $M_{\rm occ}$ lowest-energy subspace eigenstates unless the gap at the Fermi level is unresolved. In that case, to avoid abrupt changes in the electron density, we select linear combinations of the nearly degenerate orbitals that maximize the overlap with the occupied subspace from the previous SCF iteration (Appendix~\ref{app:benchmark-params}).

\subsubsection{Density mixing}

We form $\rho_n^{\rm out}$ from the stored occupied orbitals, normalize its integral to $N_{\rm e}$, and evaluate the energy per cell $E_n$ using Eq.~\eqref{eq:ks-grid-energy}. The density residual $\Delta\rho_n=\rho_n^{\rm out}-\rho_n^{\rm in}$ has relative norm $e_n=\|\Delta\rho_n\|_h/\|\rho_n^{\rm out}\|_h$.

We subtract the spatial mean of $\Delta\rho_n$ to preserve the electron number. Long-wavelength density fluctuations can induce large changes in the Hartree potential~\cite{kresse1996,herbst2021}. To damp them, we assume a local Thomas--Fermi
response $\delta\rho=-s_0\,\delta v$ with $s_0>0$, which gives
\begin{equation}
 (I+s_0 hK)\,\delta\rho_n=\Delta\rho_n-\overline{\Delta\rho_n} .
 \label{eq:scf-dielectric}
\end{equation}
We solve Eq.~\eqref{eq:scf-dielectric} for the screened density correction $\delta\rho_n$ by the conjugate gradient (CG) method with intermediate QTT rounding. Anderson mixing~\cite{anderson1965} selects weights $a_k$ for the most recent iterations $k$ by minimizing the norm of $\sum_k a_k\delta\rho_k$ with regularization and the constraint $\sum_k a_k=1$. The next input density is
\begin{equation}
 \rho_{n+1}^{\rm in}=\sum_k a_k\big(\rho_k^{\rm in}+\eta_n\delta\rho_k\big).
 \label{eq:scf-mixed-density}
\end{equation}
Here $\eta_n$ is the mixing fraction. We normalize the new density to $N_{\rm e}$. If $e_n$ grows too rapidly, we reduce $\eta_n$ and discard the mixing history.

\subsubsection{Verification of the equilibrium state}
\label{subsubsec:scf-verification}

For $n\ge2$, we trigger an independent check when both the density residual and the energy change meet their tolerances, $e_n\le\varepsilon_\rho$ and $|E_n-E_{n-1}|<\varepsilon_E$. We diagonalize $H[\rho_n^{\rm out}]$ in the subspace spanned by the $M_{\rm occ}$ occupied orbitals, compress the resulting canonical orbitals $\psi_i^{\rm can}$, and rebuild $\rho^{\rm can}$ and $H[\rho^{\rm can}]$ from the stored orbitals. Each solver recomputes the Rayleigh quotients $\epsilon_i^{\rm can}$ with this Hamiltonian and evaluates the largest normalized residual in its own representation,
\begin{equation}
 \max_{1\le i\le M_{\rm occ}}
 \frac{\|H[\rho^{\rm can}]\psi_i^{\rm can}-\epsilon_i^{\rm can}\psi_i^{\rm can}\|_h}
      {\|\psi_i^{\rm can}\|_h}.
 \label{eq:scf-saved-residual}
\end{equation}
For QTT orbitals, we add the tolerance for rounding $T_{\rm FD2}\psi_i^{\rm can}$ to this maximum and require the sum to lie below the residual threshold. For dense orbitals, the same threshold applies directly to the maximum. We also require $\|\rho^{\rm can}-\rho_n^{\rm in}\|_h/\|\rho^{\rm can}\|_h\le\varepsilon_\rho$. For the same stored state, the energies per cell evaluated with the SCF and verification tolerances must agree within $\varepsilon_E$. Finally, the orthogonality error $\|S_{\rm occ}-I\|_F$ and the electron-number error $|\sum_{i=1}^{M_{\rm occ}}f_i\|\psi_i^{\rm can}\|_h^2-N_{\rm e}|$ must each lie below their prescribed tolerances. Here $(S_{\rm occ})_{ik}=\langle\psi_i^{\rm can},\psi_k^{\rm can}\rangle_h$.

 With $\chi_{\max}=\max_{i,q}r_q^{(i)}$ over all $M$ orbitals, QTT storage scales as $O(M\chi_{\max}^2\log N)$ compared with $O(MN)$ for dense arrays. For bounded operator ranks and comparable intermediate bond dimensions, $M$ single-orbital contractions cost $O(M\chi_{\max}^3\log N)$. In shared tangent coordinates, all pairwise inner products among $O(M)$ projected vectors cost $O(M^2\chi_{\max}^2\log N)$. The coefficient eigenproblems cost $O(Mm^3)$ per sweep, where $m$ is the number of search directions retained in the shared QTT tangent space (Appendix~\ref{app:lrrap-derivation}). Total SCF time in practice also depends on the operator ranks, the number of QTCI samples, and the iteration count.

\subsection{Real-time propagation}
\label{sec:method-tvt}

\begin{table}[t]
\caption{Propagation from $t$ to $t+\Delta t$.}
\label{tab:tvt-algorithm}
\begin{ruledtabular}
\begin{tabular}{@{}r@{\enspace}p{0.91\columnwidth}@{}}
1. & Apply $U_T(\Delta t/2)$ to obtain $\psi_i^{\rm mid}$ (Eq.~\eqref{eq:method-tvt-step}).\\
2. & Fit the midpoint density $\rho^{\rm mid}$ from the intermediate orbitals by QTCI and apply the open-boundary Hartree QTTO $hK$ to obtain $v_{\rm H}=hK\rho^{\rm mid}$ (Eqs.~\eqref{eq:ks-electrostatic} and~\eqref{eq:hartree-qtto-product}).\\
3. & Fit the diagonal phase $U_V$ at the midpoint by QTCI and check it at independent points. Apply it to each $\psi_i^{\rm mid}$ and round.\\
4. & Apply the second kinetic half-step and round. Record $N_{\rm e}(t+\Delta t)$, $d(t+\Delta t)$, and the bond dimensions of the resulting orbitals.\\
\end{tabular}
\end{ruledtabular}
\end{table}

We solve the time-dependent KS equations~\cite{runge1984},
\begin{equation}
 i\partial_t\psi_i(x,t)=\bigl[T_{\rm FD8}+v[\rho(t)](x)+x\mathcal E(t)\bigr]\psi_i(x,t),
 \label{eq:method-tdks}
\end{equation}
with open boundaries. Within the adiabatic approximation, we evaluate $v[\rho]$ at the instantaneous density. Table~\ref{tab:tvt-algorithm} summarizes one time step.

\subsubsection{Second-order Trotterization}

Second-order Trotterization places a local-potential step between two kinetic half-steps~\cite{strang1968,castro2004,niedermeier2026},
\begin{equation}
 \psi_i(t+\Delta t)
 =U_T\!\left(\tfrac{\Delta t}{2}\right)
   U_V\!\bigl(\Delta t;\,\rho^{\rm mid},t+\tfrac{\Delta t}{2}\bigr)\,U_T\!\left(\tfrac{\Delta t}{2}\right)\psi_i(t).
   \label{eq:method-tvt-step}
\end{equation} 

We approximate the kinetic propagator $\exp(-i\tau T_{\rm FD8})$ by $U_T(\tau)$. The first kinetic half-step yields the intermediate orbitals $\psi_i^{\rm mid}=U_T(\Delta t/2)\psi_i(t)$, from which we compute the midpoint density $\rho^{\rm mid}(x)=\sum_{i=1}^{M}f_i|\psi_i^{\rm mid}(x)|^2$. The local-potential propagator $U_V$ then multiplies each orbital by the phase factor $\exp[-i\Delta t\,(v[\rho^{\rm mid}](x)+x\mathcal E(t+\Delta t/2))]$.

We approximate the local phase factor $\exp[-i\Delta t\,(v[\rho^{\rm mid}](x)+x\mathcal E(t+\Delta t/2))]$ by QTCI~\cite{niedermeier2026} and represent it as a diagonal QTTO. To apply this operator to an orbital, we contract the operator and orbital tensors site by site, proceeding from both ends of the train toward the center. At each step, a QR factorization produces a canonical output tensor and passes the remaining factor to the next site toward the center.

The largest eigenvalue of the kinetic operator $T_{\rm FD8}$ scales as $h^{-2}$, so that grid refinement at fixed $\Delta t$ leads to increasingly large phase shifts for high-energy modes. For an eigenvalue $\lambda$ of $T_{\rm FD8}$, the $[2/2]$ Pad\'e approximation to the kinetic half-step factor $\exp(-i\lambda\Delta t/2)$ equals $-1$ at $\lambda\Delta t/2=\sqrt{12}$ and approaches $+1$ as $\lambda\Delta t\to\infty$. Over two kinetic half-steps, high- and low-energy modes can therefore acquire nearly identical phases, giving rise to numerical splitting resonances~\cite{faou2011} (Appendix~\ref{app:stability-controls}). To avoid this phase recurrence, we construct a unitary, phase-bounded kinetic propagator whose accumulated phase magnitude over the two half-steps increases monotonically with $\lambda$ and remains below $2\pi/3$ on every grid. We apply the four shifted inverses in Eq.~\eqref{eq:method-partial-fractions} to each orbital in a single QTT sweep. After each propagation substep, we compress the updated QTT orbital using truncated SVDs with thresholds determined by the orbital tolerance $\varepsilon_{\rm orb}$ (Appendix~\ref{app:h2-local-phases}).

\subsubsection{Observables and spectral conventions}

At each step we compute the remaining electron number $N_{\rm e}(t)=\sum_i f_i\|\psi_i(t)\|_h^2$. The position QTTO gives the electronic dipole $d(t)=-\sum_i f_i\langle\psi_i(t),x\psi_i(t)\rangle_h$ in $e a_0$. To measure linear response, we apply a weak $\delta$-kick $\psi_i(0^+)=e^{i\kappa x}\psi_i(0^-)$~\cite{yabana1996,marques2003} with $\kappa=10^{-3}\,a_0^{-1}$. We Fourier transform the induced dipole $\delta d(t)=d(t)-d(0)$ over $[0,T_{\rm end}]$ using the half-cosine window $w_{\rm cos}(t)=[1+\cos(\pi t/T_{\rm end})]/2$. With this choice of kick and Fourier sign, the dipole strength function in atomic units is
\begin{equation}
 S(\omega)=-\frac{2\omega}{\pi}\operatorname{Im}\int_0^{T_{\rm end}} e^{-i\omega t}\,w_{\rm cos}(t)\,\frac{\delta d(t)}{-\kappa}\,dt.
 \label{eq:method-absorption}
\end{equation}

For strong-field HHG, we apply a 30-cycle driving field $\mathcal E(t)=\mathcal E_0\min[\omega_0t/(20\pi),1]\sin(\omega_0t)$, where $\mathcal E_0$ is the peak field amplitude and $\omega_0$ is the fundamental angular frequency. We evaluate the dipole acceleration at interior time points $t_n=n\Delta t$ using the centered finite difference $\ddot d(t_n)=[d(t_{n+1})-2d(t_n)+d(t_{n-1})]/\Delta t^2$. After subtracting the time-averaged acceleration $\langle\ddot d\rangle_t$, we apply a Hann window $w_{\rm H}(t)$ and compute the harmonic power spectrum $P(\omega)=\bigl|\int_0^{60\pi/\omega_0}e^{-i\omega t}w_{\rm H}(t)[\ddot d(t)-\langle\ddot d\rangle_t]\,dt\bigr|^2$~\cite{burnett1992,castro2004epjd,tancogne2017}.

\begin{figure*}[t]
\centering
\includegraphics[width=.88\linewidth]{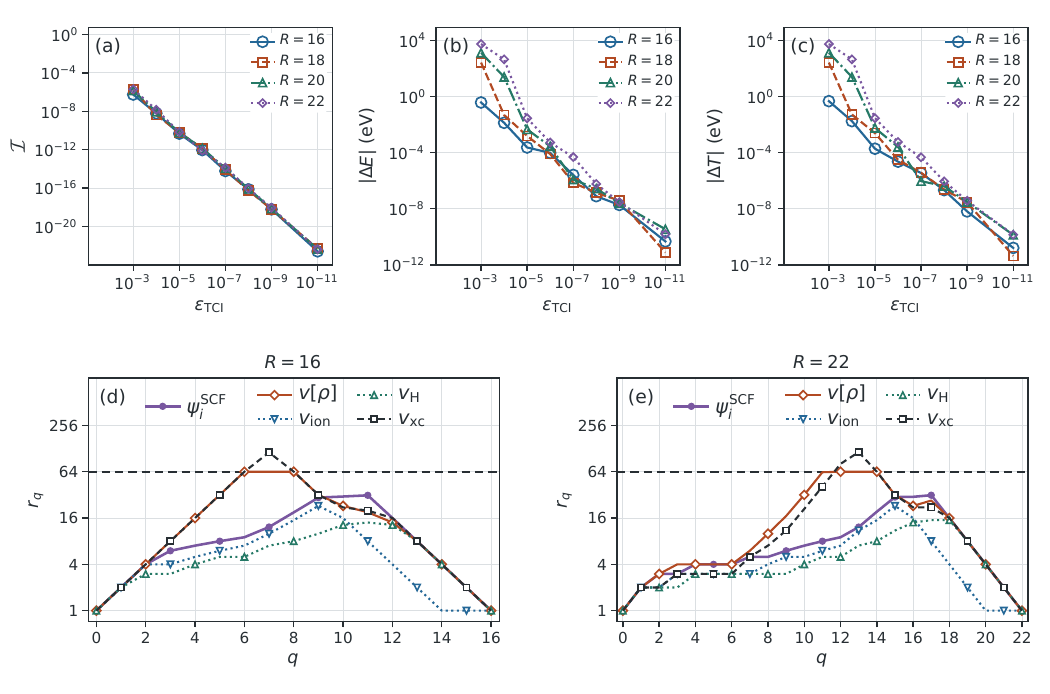}
\caption{Orbital compression in periodic $\mathrm{H}_{100}$. (a) Maximum infidelity $\mathcal I=\max_i\mathcal I_i$ over the 50 occupied orbitals. (b) Absolute total-energy error $|\Delta E|$. (c) Absolute kinetic-energy error $|\Delta T|$. Panels (a)--(c) compare the QTCI fits with the dense solution on each grid before reorthonormalization. (d) and (e) Bond dimensions $r_q$ of the orbitals and potentials, with $q$ counted from the least significant bit. The $\psi_i^{\rm SCF}$ curve gives the mean over the 50 occupied orbitals at the final SCF iteration. The horizontal dashed line marks $\chi_{\rm cut}=64$ for these orbitals and $v[\rho]$. The separate fits of $v_{\rm ion}$, $v_{\rm H}$, and $v_{\rm xc}$ use $\varepsilon_{\rm TCI}=10^{-8}$ and $\chi_{\rm cut}=2048$, the same cutoff as in (a)--(c).}
\label{fig:h100-occupied-fit-sweep}
\end{figure*}

\section{Results}
\label{sec:results}

\subsection{Self-consistent calculation of a 100-atom hydrogen chain}
\label{subsec:h100-chain-scf}

We study a periodic one-dimensional hydrogen chain with 100 atoms ($\mathrm{H}_{100}$)~\cite{stoudenmire2012,motta2017,motta2020}. The nuclei are spaced by $4\,a_0$ in a cell of length $400\,a_0$. We first fit the 50 occupied orbitals by QTCI. On each grid ($R=16,18,20,22$), we compare each fit $\psi_i$ with the corresponding converged dense SCF orbital $\psi_i^{\rm ref}$. The orbital infidelity is $\mathcal I_i=1-|\langle\hat\psi_i^{\rm ref},\hat\psi_i\rangle_h|^2$, where a hat denotes normalization in the grid norm.
The largest orbital infidelity scales approximately as $\varepsilon_{\rm TCI}^2$ on all four grids (Fig.~\ref{fig:h100-occupied-fit-sweep}(a)). Even at low infidelity, the total- and kinetic-energy errors can be large on fine grids (panels (b) and (c)). The kinetic energy depends on orbital gradients, which amplify short-wavelength errors in the fits.
The finest grid has $2^6$ times as many points as the coarsest, yet the 50 occupied SCF orbitals require only $3.6\%$ more QTT storage. As shown in Fig.~\ref{fig:h100-occupied-fit-sweep}(d) and (e), the mean bond dimension reaches nearly the same maximum on both grids ($R=16,22$) and remains small at the shorter length scales resolved only on the finer grid ($R=22$).

Both dense and QuanticsKS solvers give nearly identical densities and total energies on all four grids (Table~\ref{tab:h100-scf-verification}). Both update $M=56$ KS orbitals, of which $M_{\rm occ}=50$ are doubly occupied and six are unoccupied. We initialize them by multiplying distinct Fourier modes by a common periodic envelope and orthonormalizing the products (Appendix~\ref{app:benchmark-params}).

\begin{figure}[t]
\centering
\includegraphics[width=.99\linewidth]{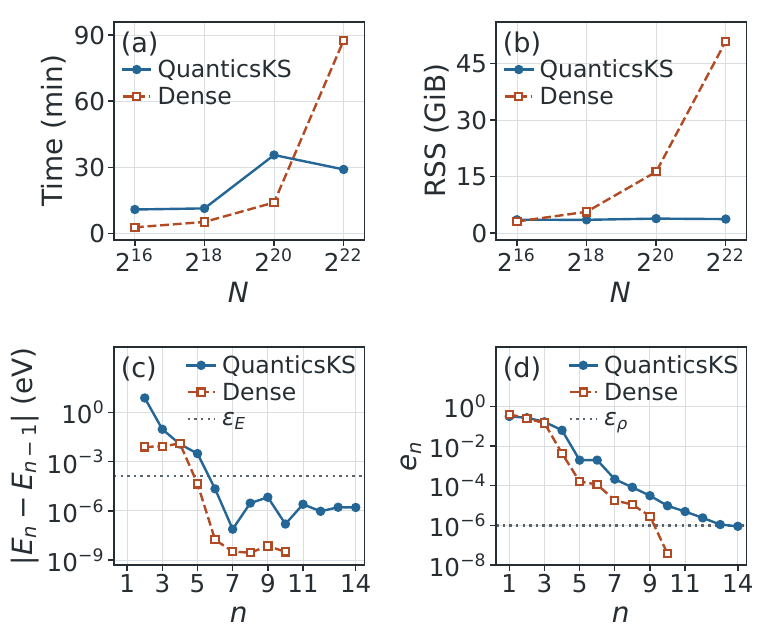}
\caption{Periodic $\mathrm{H}_{100}$ with direct sampling in QuanticsKS. (a) Wall time and (b) peak RSS for both SCF solvers. At $R=22$, panels (c) and (d) show the absolute energy difference and the relative density residual $e_n$ at iteration $n$. The final residual uses the canonical output density. Dotted lines mark the thresholds for verification.}
\label{fig:h100-scf-benchmark}
\end{figure}

The dense solver is faster on the three coarser grids ($N=2^{16}, 2^{18}, 2^{20}$). On the finest grid ($N=2^{22}$), QuanticsKS takes about one-third of the time taken by the dense solver, using either direct sampling or a fitted potential (Table~\ref{tab:h100-scf-verification}). 
The peak resident set size (RSS) of QuanticsKS varies little across grids due to the modest growth in bond dimension and orbital storage, while the peak RSS of the dense solver grows drastically with grid size. As $N$ increases from $2^{16}$ to $2^{22}$, the peak RSS of the dense solver rises from 3.09 to 50.84~GiB (Fig.~\ref{fig:h100-scf-benchmark}(b)).

In Fig.~\ref{fig:h100-scf-benchmark}(c, d), we present how the energy difference and density residual change with iteration number $n$ at $R=22$. The energy difference meets its threshold well before the density residual does. 

At a fixed $\varepsilon_{\rm TCI}$, the maximum residual norm over the occupied QuanticsKS orbitals increases with grid refinement but remains below the acceptance threshold. At $R=22$, doubling $\chi_{\rm cut}$ for the effective potential has little effect on this maximum when the density and orbitals are held fixed. Appendix~\ref{app:chain-grid} shows how the energy and residuals vary with grid spacing and compares the bond dimensions and equilibrium orbitals.

\begin{table*}[t]
\caption{QuanticsKS compared with dense SCF for periodic $\mathrm{H}_{100}$. We evaluate the absolute energy difference per 100-atom cell from the saved orbitals on a common full grid using Eq.~\eqref{eq:ks-grid-energy}. The density error is $e_\rho=1-|\langle\hat\rho^{\rm ref},\hat\rho\rangle_h|^2$. Wall time and peak resident set size (RSS) exclude this comparison. The number of SCF iterations is given in parentheses. Bold indicates where QuanticsKS outperforms. We run the calculations using 4 cores of the Intel Xeon Gold 6330 processor.}
\label{tab:h100-scf-verification}
\renewcommand{\arraystretch}{1.12}
\begin{ruledtabular}
\begin{tabular}{ccccccc}
 & \multicolumn{2}{c}{Error relative to dense SCF} & \multicolumn{2}{c}{Wall time (min)} & \multicolumn{2}{c}{Peak RSS (GiB)} \\
\cline{2-3}\cline{4-5}\cline{6-7}
$R$ & $|\Delta E|$ (eV) & Density error $e_\rho$ & QuanticsKS & Dense & QuanticsKS & Dense \\
\hline
16 & $1.45\times10^{-10}$ & $5.82\times10^{-14}$ & 10.82 (14) & 2.73 (10) & 3.55 & 3.09 \\
18 & $5.68\times10^{-10}$ & $3.36\times10^{-13}$ & 11.32 (14) & 5.17 (10) & \textbf{3.53} & 5.66 \\
20 & $5.93\times10^{-10}$ & $3.97\times10^{-13}$ & 35.54 (19) & 13.99 (10) & \textbf{3.86} & 16.27 \\
22 & $5.66\times10^{-10}$ & $3.42\times10^{-13}$ & \textbf{29.01} (14) & 87.62 (10) & \textbf{3.73} & 50.84 \\
$22^\ast$ & $5.19\times10^{-10}$ & $3.40\times10^{-13}$ & \textbf{18.56} (14) & 54.68 (10) & \textbf{3.78} & 50.84 \\
\end{tabular}
\end{ruledtabular}
$\ast$~In this separate paired run, QuanticsKS reused a fitted potential across orbitals. The other runs used direct sampling.
\end{table*}

\subsection{Band structure of monolayer graphene}
\label{subsec:graphene}
We now study monolayer graphene with a two-carbon primitive cell and a lattice constant of $2.46$~\AA. We use a $16\times16\times128$ spatial grid with a spacing of $0.154$~\AA{} along each in-plane primitive vector and $0.156$~\AA{} perpendicular to the layer. We use the spin-unpolarized Perdew--Burke--Ernzerhof (PBE) functional and a norm-conserving PseudoDojo pseudopotential for carbon with a nonlinear core correction, and Fermi--Dirac smearing of $0.02$~eV. 

Four valence states of $2s$ and $2p$ orbitals of one carbon atom are considered. For the two-carbon unit cell, we represent each of the eight bands by a single QTT with $R=23$ bits. 
We group the binary bits by coordinate (from coarse to fine scales within each group)~\cite{ritter2024,garciaripoll2021} in the order $z$--$y$--$x$--$k_x$--$k_y$, with $7,4,4,4,4$ bits, respectively. Here $z$ is the direction perpendicular to the layer, $x$ and $y$ index the two in-plane primitive directions, and $k_x$ and $k_y$ label the in-plane momentum mesh. 
Keeping the momentum bits at the end allows us to contract them with the occupations and $k$-point weights when forming the spatial density.
We form the FD8 kinetic QTTO from shifts with Bloch phases, using periodic in-plane shifts and zero extension out of plane. The Hartree potential is constructed using in-plane Fourier transforms and a Green-function QTTO for the Coulomb kernel. The PBE potential is constructed using Libxc and FD8 first-derivative QTTOs for the gradient and divergence. We fit the local ionic potential and combine it with the Hartree and PBE potentials into a diagonal QTTO that acts identically at each momentum. The nonlocal pseudopotential is applied to the QTT wavefunctions by contracting the spatial sites against its projectors and reconstructing the projected contributions with their channel weights. We use one-site variational fits for the kinetic and combined local actions, the nonlocal projection and reconstruction, and the final sum.

\begin{figure}[t]
\centering
\includegraphics[width=.99\linewidth]{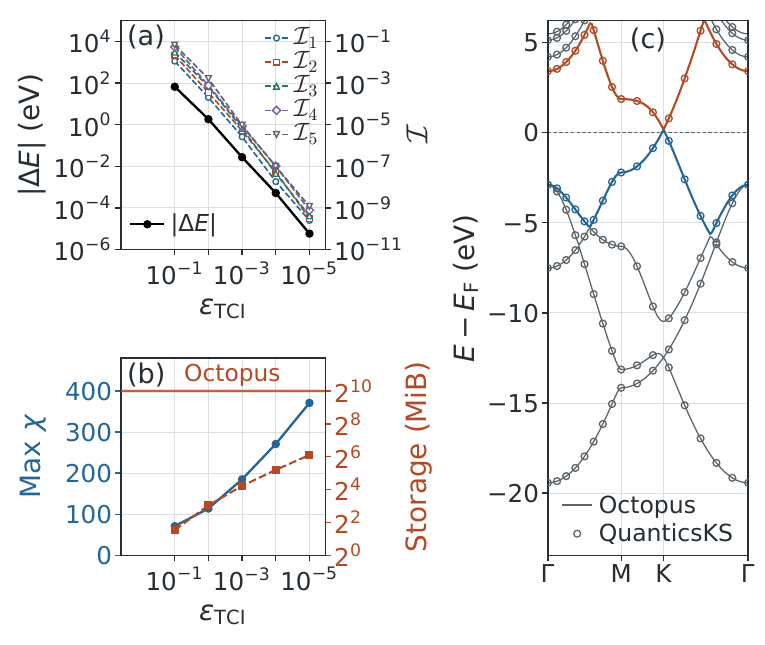}
\caption{Monolayer graphene. (a) Absolute total-energy difference (left) and importance-sampled orbital infidelities for bands 1--5 on the joint grid (right), relative to Octopus using different TCI tolerances. (b) Largest bond dimension among the eight orbital QTTs (left) and their combined storage (right). The horizontal line marks the storage of the dense orbital arrays. (c) Octopus band structure along $\Gamma$--M--K--$\Gamma$ (lines) and real parts of the QuanticsKS Rayleigh quotients at mesh points on the path (circles, $\varepsilon_{\rm TCI}=10^{-5}$). Energies are relative to the Fermi level.}
\label{fig:graphene-bands}
\end{figure}

We construct the electron density from the QTT-formed orbitals compressed with five TCI tolerances ranging from $10^{-1}$ to $10^{-5}$, update the Hartree and PBE exchange--correlation potentials, and apply the resulting KS Hamiltonian to the QTT orbitals.
Tightening $\varepsilon_{\rm TCI}$ reduces both the total-energy difference and the KS orbital wavefunction infidelities, as illustrated in Fig.~\ref{fig:graphene-bands}(a). At $\varepsilon_{\rm TCI}=10^{-5}$, the total energy calculated by QuanticsKS differs from the Octopus value by $5.77\times10^{-6}$~eV, with estimated orbital infidelities of order \mbox{$10^{-10}$--$10^{-9}$} for bands below and close to the Fermi energy. The eight orbital QTTs have a maximum bond dimension of 371 and require only 69~MiB of memory, about $1/15$ of the storage of the dense orbital arrays (Fig.~\ref{fig:graphene-bands}(b)).
In Fig.~\ref{fig:graphene-bands}(c), we plot the graphene band structure along the $\Gamma$--M--K--$\Gamma$ path using the tolerance $10^{-5}$. At the corresponding momentum points, the KS energies obtained with QuanticsKS (open circles) closely follow the Octopus bands (solid lines).

\subsection{Out-of-equilibrium dynamics}
\label{subsec:h2-realtime}
\begin{figure}[t]
\centering
\includegraphics[width=.7\linewidth]{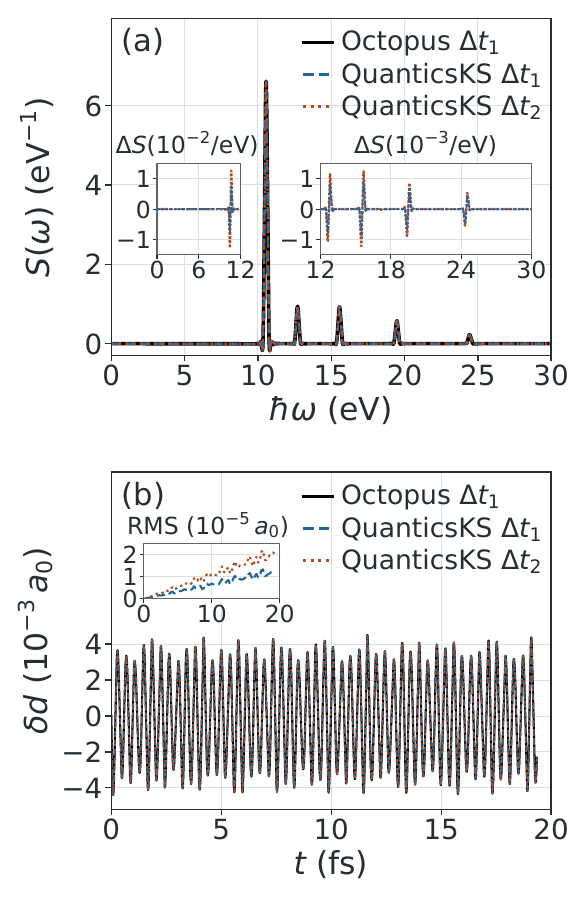}
\caption{Weak-perturbation response of isolated 1D $\mathrm{H}_2$. (a) Dipole strength function $S(\omega)$. The main panel shows QuanticsKS at $\Delta t_1=0.0006$~fs and $\Delta t_2=0.0012$~fs and Octopus at $\Delta t_1$. The insets show $\Delta S=S-S^{\rm ref}$ over \(0\)--\(12\) and \(12\)--\(30\)~eV. (b) Induced dipole $\delta d(t)$ for QuanticsKS at $\Delta t_1=0.0006$~fs and $\Delta t_2=0.0012$~fs and Octopus at $\Delta t_1$. The inset shows the root-mean-square dipole difference in each of 80 equal time intervals. $R=15$, $L=30\,a_0$, $\kappa=10^{-3}\,a_0^{-1}$, $\varepsilon_{\rm orb}=10^{-7}$ are used.   }
\label{fig:h2-weak-response}
\end{figure}

\begin{figure}[!t]
\centering
\includegraphics[width=.75\linewidth]{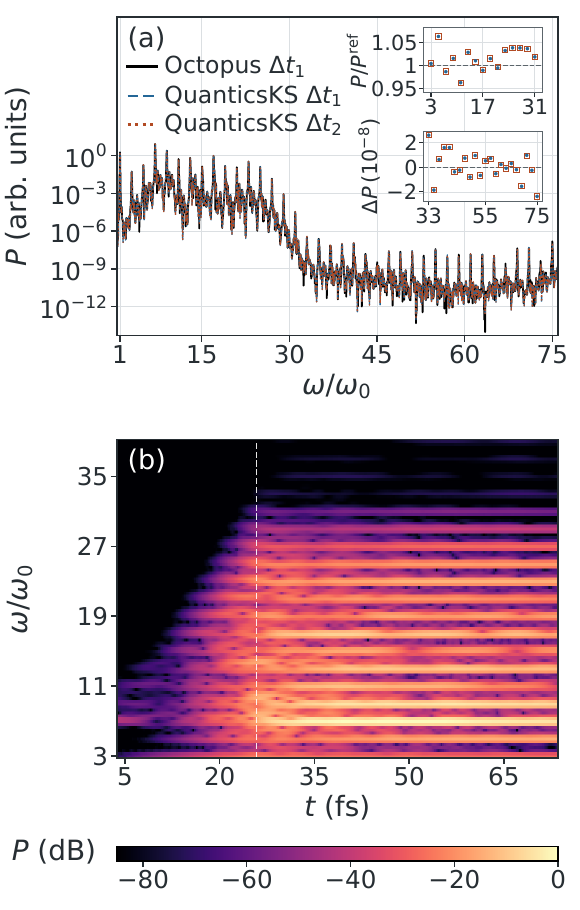}
\caption{Strong-field HHG in an isolated 1D $\mathrm{H}_2$ molecule. $R=15$, $L=189\,a_0$, and $\varepsilon_{\rm orb}=10^{-7}$ are used. (a) Harmonic power spectra obtained from the dipole acceleration for QuanticsKS at $\Delta t_1=0.00066$~fs and $\Delta t_2=2\Delta t_1$ and for Octopus at $\Delta t_1$ (black). The insets show the QuanticsKS peak-power ratio $P/P^{\rm ref}$ from the 3rd to the 31st harmonic (top) and the difference $\Delta P=P-P^{\rm ref}$ from the 33rd to the 75th harmonic (bottom), using $\Delta t_1$ (circles) or $\Delta t_2$ (squares).
Here $P^{\rm ref}$ is the Octopus peak power using $\Delta t_1$. Each peak is the maximum within $\pm0.25$ of an odd harmonic order. The vertical scale in the bottom inset is linear for $|\Delta P|\le10^{-8}$ and logarithmic elsewhere. The dashed lines mark unity (top) and zero (bottom). (b) QuanticsKS HHG spectra using $\Delta t_1$ with a three-cycle window. Power is expressed in dB relative to the maximum in the displayed band. The dashed line marks the end of the 10-cycle ramp-up at $26$~fs.}
\label{fig:h2-hhg-spectra}
\end{figure}

To benchmark the time-dependent dynamics of QuanticsKS, we study an isolated 1D $\mathrm{H}_2$ molecule with the two nuclei fixed $1.6\,a_0$ apart. We use a uniform grid of $N=2^R$ points ($R=12,\ldots,16$) with open boundary conditions. For linear absorption following a weak $\delta$-kick, we use LDA in a box of length $30\,a_0$. For strong-field HHG, we use spin-unpolarized EXX in a box of length $188.97\,a_0$. 
In both cases, QuanticsKS and Octopus start from the same doubly occupied equilibrium orbital obtained with Octopus. We use converged Octopus Crank--Nicolson calculations with a quasi-minimal residual (QMR) solver at the same grid spacing $h$ as the reference~\cite{marques2003,octopus2020,castro2004} (Appendix~\ref{app:octopus-solvers}). We use \(R=15\) in Table~\ref{tab:h2-realtime-summary}(a) and Figs.~\ref{fig:h2-weak-response} and~\ref{fig:h2-hhg-spectra}.
At the smaller time step \(\Delta t_1\), this is the finest grid on which Octopus converged at every step for both drives. In each figure, we compare the QuanticsKS runs at \(\Delta t_1\) and \(\Delta t_2=2\Delta t_1\) with the same Octopus trajectory at \(\Delta t_1\).

After a weak $\delta$-kick~\cite{yabana1996,marques2003,castro2006pssb}, QuanticsKS and Octopus both predict a dominant absorption peak near \(10.56\)~eV (Fig.~\ref{fig:h2-weak-response}(a)). The root-mean-square difference between their induced dipoles grows with time (panel (b)). Even over the final quarter of the propagation, the relative RMS difference remains below 0.7\% and decreases to 0.4\% upon halving the time step.

Under strong driving~\cite{castro2004epjd,castro2006pssb}, the QuanticsKS and Octopus spectra in Fig.~\ref{fig:h2-hhg-spectra}(a) show the same prominent odd harmonics and a sharp decrease in power beyond the 31st harmonic.
Figure~\ref{fig:h2-hhg-spectra}(b) shows that progressively higher harmonics emerge as the field amplitude ramps up. Once the field reaches its peak amplitude at $26$~fs, the harmonic signals are nearly fixed.

Table~\ref{tab:h2-realtime-summary}(a) reports the spectral error $e_{\rm spec}$ relative to Octopus at $\Delta t_1$. For the weak perturbation, we measure $e_{\rm spec}=1-|\langle S,S^{\rm ref}\rangle|^2/(\|S\|^2\|S^{\rm ref}\|^2)$, where $S$ contains samples of the dipole strength function from 0 to 30~eV over a propagation of $\sim20$~fs. For HHG, we calculate $e_{\rm spec}=1-|\langle P,P^{\rm ref}\rangle|^2/(\|P\|^2\|P^{\rm ref}\|^2)$, where $P$ contains the peak powers of the odd harmonics from the 3rd to the 39th over $78$~fs. Here, the superscript $\rm ref$ denotes the Octopus results using $\Delta t_1$.
Both the spectral error and the final orbital infidelity are below $10^{-4}$ for both drives. For both drives, halving $\Delta t$ changes the induced dipole more than tightening $\varepsilon_{\rm orb}$ by a factor of 100 (see Table~\ref{tab:dipole-contrasts} in Appendix~\ref{app:dipole-comparison}). 

As shown in Table~\ref{tab:h2-realtime-summary}(b), the propagation time of QuanticsKS grows more slowly with grid refinement than that of Octopus. For the weak perturbation, Octopus was faster at $R=12$ and QuanticsKS at $R=13$--$15$. At $R=16$, Octopus did not complete the propagation within 72~h. For HHG, QuanticsKS was faster at $R=15$ and $16$. This behavior reflects the modest growth in orbital bond dimensions as each doubling of the grid size adds only one QTT site. However, compressing a single doubly occupied orbital saves too little memory to offset the overhead of the Julia runtime and temporary arrays, resulting in higher peak memory usage.

\begin{table}[t]
\caption{Propagation of isolated 1D $\mathrm{H}_2$ at $\Delta t_1$ and $\varepsilon_{\rm orb}=10^{-7}$. (a) Spectral error $e_{\rm spec}$ and final orbital infidelity $\mathcal I_1$ relative to Octopus for the runs in Figs.~\ref{fig:h2-weak-response} and \ref{fig:h2-hhg-spectra}. (b) QuanticsKS times span the first and last recorded samples. Octopus times sum the step timers. Bold indicates where QuanticsKS outperforms. We run the calculations using one core of the Intel Xeon Gold 6330 processor.}
\label{tab:h2-realtime-summary}
\centering
\footnotesize\renewcommand{\arraystretch}{1.14}
\setlength{\tabcolsep}{1.6pt}
\begin{tabular*}{\linewidth}{@{\extracolsep{\fill}}lcccc@{}}
\toprule
\multicolumn{3}{@{}l}{(a) Accuracy ($R=15$)} & \multicolumn{2}{c}{Peak RSS (GiB)} \\
\cmidrule(lr){4-5}
Drive & $e_{\rm spec}$ & $\mathcal I_1$ & QuanticsKS & Octopus \\
\midrule
Weak & $1.81\times10^{-6}$ & $1.23\times10^{-10}$ & 2.32 & 0.16 \\
HHG  & $8.00\times10^{-5}$ & $1.15\times10^{-5}$ & 2.15 & 0.16 \\
\bottomrule
\end{tabular*}\par
\smallskip
\begin{tabular*}{\linewidth}{@{\extracolsep{\fill}}ccccc@{}}
\multicolumn{5}{@{}l}{(b) Propagation time (h)} \\
 & \multicolumn{2}{c}{Weak perturbation} & \multicolumn{2}{c}{HHG} \\
\cmidrule(lr){2-3}\cmidrule(lr){4-5}
$R$ & QuanticsKS & Octopus & QuanticsKS & Octopus \\
\midrule
12 & 1.65 & 1.11 & 5.13 & 0.29 \\
13 & \textbf{2.68} & 2.89 & 5.99 & 1.19 \\
14 & \textbf{2.81} & 8.59 & 7.33 & 4.35 \\
15 & \textbf{2.86} & 29.41 & \textbf{5.74} & 16.56 \\
16 & 3.64 & $\ast$ & \textbf{6.41} & 68.06 \\
\bottomrule
\end{tabular*}\par
\smallskip
\parbox{\linewidth}{$\ast$~Octopus reached the 72-h limit at $t=18.29$~fs with QMR convergence warnings.}
\end{table}

\section{Discussion}
\label{sec:discussion}

In this work, we present QuanticsKS, an efficient QTT/QTCI-based algorithm for solving the time-dependent KS equations. We demonstrate that the KS orbitals and Hamiltonian can be compactly represented in QTT and QTTO form, respectively, and that tensor operations enable efficient self-consistent DFT and TDDFT calculations directly in the compressed representation.

%%%%%%%%%

QTTs share the same tensor structure as the MPSs used in lattice model calculations, but the sites being partitioned are different. In a lattice MPS, the bond dimension bounds the Schmidt rank across a cut between physical sites. The entanglement area law helps explain why compact MPS approximations are possible~\cite{verstraete2006,schollwock2011} to represent the ground state in gapped systems.
In a QTT, the sites instead encode binary digits associated with different coordinate scales. The Schmidt spectrum across a cut then describes correlations between groups of bits, rather than physical-site entanglement of a many-electron state. This notion of scale entanglement has been linked to real-space renormalization in tight-binding Green's functions~\cite{rohshap2025scales} and used to diagnose criticality through correlations between imaginary-time scales~\cite{rohshap2026timescale}. The shared tensor structure makes MPS algorithms such as time-dependent variational propagation applicable to QTTs~\cite{haegeman2016,chen2026}. However, many aspects of QTT design remain to be explored.

For KS orbitals, position, crystal momentum, and band index could all be encoded in a single QTT with a large bond dimension or in separate QTTs for each band or momentum. 
The grouping of these variables and the ordering of their indices also affect the efficiency of QTT compression.
The choice of basis may also affect compressibility, motivating comparisons between real-space grids, plane-wave bases, and spherical-wave bases.

QTCI constructs an efficient representation of the orbital wavefunction or operator by adaptively learning a multilinear factorization from selected nested pivot sets~\cite{ritter2024,nunez2025}. Similar to multiwavelets~\cite{gubler2025}, it exploits structure across scales, but QTCI learns how the coarse and fine indices depend on each other rather than selecting coefficients from a prescribed multiresolution basis~\cite{harrison2004}. Adaptive finite elements place spatial resolution where it is needed, whereas QTCI adapts the representation on the learnt pivot sets~\cite{motamarri2013,das2022}. An adaptive Tucker basis also reduces the representation of the Kohn--Sham problem by constructing localized factors along the spatial directions~\cite{lin2021}.

%%%%%%%%%%%%

Our calculations for the hydrogen chain and monolayer graphene show that the Kohn--Sham Hamiltonian can be constructed efficiently from the density of QTT-compressed KS orbitals. In the hydrogen-chain SCF calculation, we use LRRAP to project the orbitals and their preconditioned residuals onto the tangent space of a single reference orbital~\cite{rakhuba2019}. The resulting search directions are shared across the orbital block, but each orbital has its own update coefficients, determined subject to orthogonality constraints. The convergence of the QTT array shows that this shared space enables efficient updates across many orbitals while allowing each orbital to retain its own low-rank QTT representation.

%%%%%%%%%%%%%%%%%%
We then extend QuanticsKS to TDDFT and apply it to an $\mathrm{H}_2$ molecule. The simulations reproduced the dominant linear absorption peak after a weak perturbation and the prominent odd harmonics under strong driving. The high-harmonic calculations were also faster than the Octopus Crank--Nicolson reference on the finer grids studied.

These results establish the feasibility of compressed real-time propagation in a molecular calculation with one occupied orbital. Extending the benchmarks to systems with more occupied orbitals and to a wider range of driving conditions will clarify where the gains in runtime persist and how the memory cost changes.

%%%%%%%%%%%%%
The natural next step is to apply our QuanticsKS algorithm to larger systems with more occupied orbitals. Materials with moir\'e supercells are a perfect setting in which the multiscale representation could be useful. The orbitals vary on atomic scales within a much longer superlattice period. Tensor calculations on super-moir\'e lattice models provide a promising precedent for compressing long-period modulations~\cite{sun2025}. For KS calculations, the question is whether the savings in spatial storage persist as the cost of updating and orthogonalizing a larger set of orbitals grows.

QTT-compressed KS orbitals also provide a starting point for the explicit calculation of electronic correlation functions. In interacting lattice models, QTT has already been used to compress momentum-dependent correlation functions, with QTCI used to construct selected inputs for self-consistent nonequilibrium $GW$, fluctuation-exchange and Migdal approximation calculations at high momentum resolution and long propagation times~\cite{shinaoka2023,sroda2025, perruchoud2026}. Connecting these methods to QuanticsKS will enable a compressed representation of both KS orbitals and correlation functions in first-principles diagrammatic approaches~\cite{nilsson2017,chen2022,mushkaev2024}. Conditional-probability DFT offers a complementary direction, in which QTCI could exploit low-rank structure in the dependence of the pair density on two electron coordinates~\cite{you2026}.

QTTs can also represent the interacting many-body wavefunction itself, as recently demonstrated for the hydrogen molecule with explicit exchange symmetry~\cite{chen2026exchange}. More broadly, tensor compression gives TDDFT and nonequilibrium many-body methods a common, compact numerical representation, even though they propagate different quantities. For example, nonequilibrium $GW$+EDMFT combines nonlocal $GW$ contributions with local dynamical correlations from a quantum impurity problem~\cite{golez2019neq}. An extension of QuanticsKS could use compressed KS orbitals to construct a low-energy model and retain a compressed representation for the two-time Green's functions and screened interactions that describe its driven dynamics.

\begin{acknowledgments}
We thank P. Werner, M. \'Sroda, L. Du, and S. Meng for helpful discussions. We thank Q. Gao for carefully reading the manuscript and providing helpful feedback.
\end{acknowledgments}

\bibliography{references}

\onecolumngrid

\appendix

\counterwithout*{equation}{section}
\renewcommand{\thefigure}{S\arabic{figure}}
\renewcommand{\thetable}{S\arabic{table}}
\renewcommand{\theequation}{S\arabic{equation}}
\setcounter{figure}{0}
\setcounter{table}{0}
\setcounter{equation}{0}

\section{QTT operations}
\label{app:operator-actions}

\begin{figure}[!htbp]
\centering
\includegraphics[width=.90\textwidth]{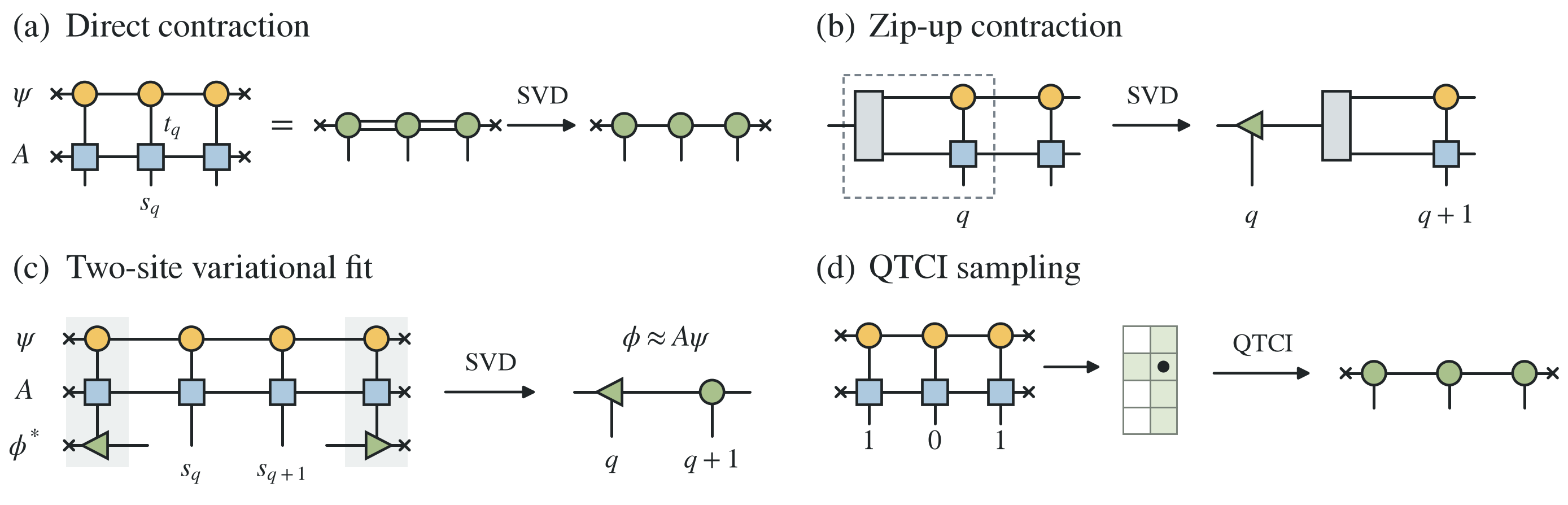}
\caption{Applying $A$ (squares) to $\psi$ (gold circles). Green tensors represent the output or its approximation. Crosses mark bonds of dimension one. (a) Each double line carries one bond from $A$ and one from $\psi$. (b) Splitting the dashed block gives one left-canonical core and the next gray factor. (c) The shaded regions contract the fixed, conjugated cores of the trial QTT $\phi$ (row $\phi^*$) with $A$ and $\psi$. The two open output bits belong to the pair being updated. (d) The dot marks the sample $(A\psi)(5)$ for $(s_1,s_2,s_3)=(1,0,1)$. Shading indicates a sampled row and column. Panel (a) is based on the matrix--vector diagram in Sec.~4.7 of Ref.~\cite{nunez2025}.}
\label{fig:qtt-operator-application}
\end{figure}

Applying a QTTO $A$ to an orbital $\psi$ can produce an intermediate QTT with much larger bond dimensions than either input. Figure~\ref{fig:qtt-operator-application} illustrates where this growth occurs and summarizes the four contraction strategies. See the numerical comparison in Appendix~\ref{app:chain-cost}.

\emph{Direct contraction.} Let $A_q(s,t)$ be the site tensors of a QTTO $A$, with output bit $s$ and input bit $t$, and let $G_q(t)$ represent the stored orbital $\psi(j)$. Contracting the input bit gives the site tensor
\begin{equation}
     F_q(s)=\sum_{t=0}^1 A_q(s,t)\otimes G_q(t)
\end{equation}
of $A\psi$. Each double line in Fig.~\ref{fig:qtt-operator-application}(a) pairs an operator bond with an orbital bond. The resulting bond dimension before SVD truncation is $r_q^{(A)}r_q^{(\psi)}$.

\emph{Zip-up contraction.} We compress the product one site at a time~\cite{stoudenmire2010}. We place both orthogonality centers at site~1 and set $C_0=1$. At site $q$ we form the dashed block $B_q(s)=C_{q-1}F_q(s)$ in Fig.~\ref{fig:qtt-operator-application}(b) directly from $C_{q-1}$, $A_q$ and $G_q$. We group the left bond and $s$ into a row index and the two right bonds into a column index. After a truncated SVD, $B_q\simeq U\Sigma W^\dagger$, we reshape $U$ into the left-canonical output tensor and pass $C_q=\Sigma W^\dagger$ to the next site. After site $R-2$, we contract the last two sites, split the resulting tensor by SVD and perform a final truncation sweep~\cite{fishman2022}.

\emph{Two-site variational fitting.} We minimize $\|\phi-A\psi\|_h$ by varying two adjacent tensors of a trial QTT $\phi$ while holding the others fixed. On either side of this pair, we contract the fixed canonical tensors of $\phi$ in conjugate form with the corresponding tensors of $A$ and $\psi$, forming the two shaded environments in Fig.~\ref{fig:qtt-operator-application}(c). Contracting them with the central pair of product tensors gives the optimal two-site tensor before truncation, which we split by SVD before advancing to the next pair~\cite{fishman2022}. The calculations in Appendix~\ref{app:chain-cost} use two sweeps per fit.

\emph{Cross interpolation.} When individual entries are inexpensive to evaluate, QTCI can fit $A\psi$ directly from samples such as the one marked by a dot in Fig.~\ref{fig:qtt-operator-application}(d). For a diagonal local potential, pointwise QTCI requires only the potential and orbital at the same grid point. This avoids representing the potential itself as a QTT. For a general QTTO, evaluating an entry of $A\psi$ requires a tensor contraction.

\section{LRRAP orbital update}
\label{app:lrrap-derivation}

LRRAP~\cite{rakhuba2019} uses one tangent space to find corrections to all $M$ orbitals. This space describes the first-order changes of a reference orbital at fixed QTT bond dimensions. We project the orbitals and their preconditioned residuals onto it to obtain shared search directions. Since the other orbitals may not lie in this space, the trial basis for orbital $i$ also retains $\psi_i$ itself (Eq.~\eqref{eq:scf-lrrap-orbital}).

The reference changes from one SCF iteration to the next. Within each iteration, the search directions remain fixed during both coefficient sweeps. We then reconstruct the orbitals, apply the Green fixed-point step (Eq.~\eqref{eq:scf-green-orbital}), and diagonalize $H_n$ in their span. Algorithm~1 summarizes the update at fixed $H_n$.

\subsection{Tangent vectors at the reference orbital}

At iteration $n$ we select $\psi_\ell$ with $\ell=1+[(n-1)\bmod M]$. To obtain the reference $\psi$, we round a copy of this orbital using the tolerance and bond-dimension cutoff in Table~\ref{tab:app-h100-params}. Its bond dimensions $\boldsymbol r=(r_1,\ldots,r_{R-1})$ fix the manifold $\mathcal M_{\boldsymbol r}$ of QTTs with ranks $\boldsymbol r$. The input orbitals remain unchanged.

Differentiating Eq.~\eqref{eq:method-qtt} at $\epsilon=0$ under $G_q\mapsto G_q+\epsilon\,\delta G_q$ produces a sum of $R$ terms, each with one varying core, which span the tangent space $T_\psi\mathcal M_{\boldsymbol r}$. Moving the orthogonality center to site~1 without truncation yields the right-canonical cores $V_2,\ldots,V_R$, and moving it to site~$R$ yields the left-canonical cores $U_1,\ldots,U_{R-1}$. Because the stored QTT represents $\sqrt h\,\psi$ (Sec.~\ref{sec:model}), a variation $\Delta$ at site $q$ defines the physical tangent component $\mathcal T_q(\Delta)$ through
\begin{equation}
 \sqrt h\,[\mathcal T_q(\Delta)](j)
 =U_1\cdots U_{q-1}\Delta(s_q)V_{q+1}\cdots V_R .
 \label{eq:lr-local-variation}
\end{equation}

Adjacent sites share a gauge redundancy. For any $r_q\times r_q$ matrix $E$, inserting $U_q(s_q)E$ at site $q$ equals inserting $E V_{q+1}(s_{q+1})$ at site $q+1$. Sweeping left to right for $q=1,\ldots,R-1$, computing $E=\sum_s U_q(s)^\dagger\delta G_q(s)$, subtracting $U_q(s)E$ from $\delta G_q(s)$, and adding $E V_{q+1}(s)$ to $\delta G_{q+1}(s)$ leaves the sum unchanged while imposing the left-orthogonal tangent gauge
\begin{equation}
 \sum_{s=0}^1 U_q(s)^\dagger\delta G_q(s)=0,\qquad q<R .
 \label{eq:lr-gauge}
\end{equation}
Site $R$ absorbs the remaining variation and is unrestricted. Stacking the vectorized entries of $\delta G_1,\ldots,\delta G_R$ into a column $z$ yields the tangent vector $\mathcal T(z)=\sum_{q=1}^{R}\mathcal T_q(\delta G_q)$.

\subsection{Tangent projection}

\begin{figure}[!htbp]
\centering
\includegraphics[width=.55\textwidth]{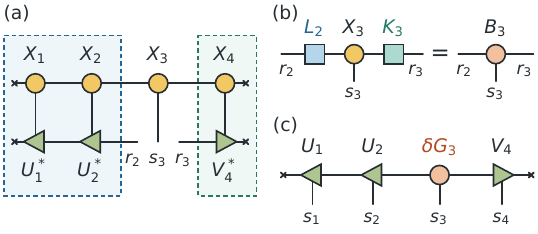}
\caption{Projection at site 3 of a four-site QTT. (a) The upper row represents $\sqrt h\,x$. Below it are the complex conjugates of the canonical tensors of the reference $\psi$. The two dashed regions contract to $L_2$ and $K_3$. (b) The remaining tensor $B_3$ has two open bonds of dimensions $r_2$ and $r_3$ and one free bit $s_3$. (c) Inserting the variation $\delta G_3$ from Eq.~\eqref{eq:lr-project} between the canonical tensors gives the site-3 term in the sum for $P_\psi x$.}
\label{fig:lr-projection}
\end{figure}

For an input QTT $x$ with cores $X_q$ and bond dimensions $p_q$, $\sqrt h\,x(j)=X_1(s_1)\cdots X_R(s_R)$, we seek the orthogonal projection $P_\psi x\in T_\psi\mathcal M_{\boldsymbol r}$ minimizing $\|x-P_\psi x\|_h$. The contraction in Fig.~\ref{fig:lr-projection}(a) pairs $x$ with the conjugated canonical cores of $\psi$ at all sites except $q$. Here $L_q$ and $K_q$ denote the left and right environments, of size $r_q\times p_q$ and $p_q\times r_q$, respectively. Starting from $L_0=K_R=1$, we compute $K_q$ from right to left and $L_q$ from left to right using
\begin{equation}
 \begin{aligned}
 L_q&=\sum_s U_q(s)^\dagger L_{q-1} X_q(s),&&q=1,\ldots,R-1,\\
 K_{q-1}&=\sum_s X_q(s)K_q V_q(s)^\dagger,&&q=R,\ldots,2 .
 \end{aligned}
 \label{eq:lr-environments}
\end{equation}

Contracting $X_q(s)$ with these environments gives the local tensor $B_q(s)=L_{q-1}X_q(s)K_q$ in Fig.~\ref{fig:lr-projection}(b). It has the same dimensions as the reference core at site $q$. Projecting out the component along $U_q$ for $q<R$ yields
\begin{equation}
 \delta G_q(s)=B_q(s)-U_q(s)\sum_t U_q(t)^\dagger B_q(t),
 \label{eq:lr-project}
\end{equation}
while $\delta G_R=B_R$ at the last site. Figure~\ref{fig:lr-projection}(c) shows the contribution of a single site to $P_\psi x$. Stacking $\operatorname{vec}(\delta G_q)$ in site order defines the tangent coordinate map $z_\psi(x)$, with $P_\psi x=\mathcal T[z_\psi(x)]$.

\emph{Proof of orthogonality.}
Let $\Delta$ be any variation at site $q$, subject to Eq.~\eqref{eq:lr-gauge} for $q<R$. Contracting all sites other than $q$ gives
\[
 \langle\mathcal T_q(\Delta),x\rangle_h
 =\sum_s\operatorname{Tr}[\Delta(s)^\dagger B_q(s)]
 =\sum_s\operatorname{Tr}[\Delta(s)^\dagger\delta G_q(s)],
\]
where the second equality uses Eq.~\eqref{eq:lr-gauge} for $q<R$ and $\delta G_R=B_R$ for $q=R$. In $\langle\mathcal T_q(\Delta),P_\psi x\rangle_h$, the site-$q$ term reproduces this expression by the canonical isometries of Sec.~\ref{sec:model}. All cross terms vanish. For $p>q$, the contraction at site $q$ contains $\sum_s\Delta(s)^\dagger U_q(s)=0$. For $p<q$, the contraction at site $p$ contains $\sum_s U_p(s)^\dagger\delta G_p(s)=0$. Therefore $\langle\eta,x-P_\psi x\rangle_h=0$ for every $\eta\in T_\psi\mathcal M_{\boldsymbol r}$, proving that $P_\psi$ is the orthogonal projector ($P_\psi^2=P_\psi=P_\psi^\dagger$) and that $\mathcal T$ is an isometry on gauge-fixed coordinates,
\begin{equation}
 \langle\mathcal T(z),x\rangle_h=z^\dagger z_\psi(x),
 \qquad
 \langle\mathcal T(z),\mathcal T(w)\rangle_h=z^\dagger w .
 \label{eq:lr-isometry}
\end{equation}
Inner products in the tangent space thus reduce to ordinary Euclidean dot products of coordinates. With the orthogonality center at site $R$, choose $\delta G_R=G_R$ and $\delta G_q=0$ for $q<R$. This gives $\mathcal T_R(\delta G_R)=\psi$, so $P_\psi\psi=\psi$.

\subsection{Shared directions and matrix elements}

For a QTTO $A$, Eqs.~\eqref{eq:lr-environments}--\eqref{eq:lr-project} also compute $z_\psi(Ax)$ without storing $Ax$ as a QTT by replacing $X_q(s)$ with $\sum_t A_q(s,t)\otimes X_q(t)$ inside the environment contractions.

Let $X=[\psi_1,\ldots,\psi_M]$ and $Z_X=z_\psi(X)$ (applied column by column). Fitting $g_i\simeq(\mu+\epsilon_i-v^{(n)})\psi_i$ by QTCI and using Eq.~\eqref{eq:scf-green-direction} gives the projected preconditioned residuals
\[
 (Z_{\rm res})_{:i}=(Z_X)_{:i}-z_\psi(\mathcal G_\mu g_i)
 \simeq z_\psi(\mathcal G_\mu\mathcal R_i)
\]
in the same reference tangent space. Near convergence, $(Z_{\rm res})_{:i}$ can be much smaller than $(Z_X)_{:i}$. To give both sets of directions comparable weight, we divide each column $z$ of a copy of $[Z_X,Z_{\rm res}]$ by $\max(\|z\|_2,\delta_{\rm col})$. We collect the $m\le2M$ retained left singular vectors of this scaled matrix in $Q$. Table~\ref{tab:app-h100-params} gives the relative and absolute cutoffs for each decomposition. By Eq.~\eqref{eq:lr-isometry}, the shared directions $d_\alpha=\mathcal T(Q_{:\alpha})$ are orthonormal. We collect them in $V=[d_1,\ldots,d_m]$.

Writing $H=H_n$, Eq.~\eqref{eq:lr-isometry} and the unscaled $Z_X$ give the reduced blocks
\begin{equation}
 \begin{aligned}
 S_{xx}&=hX^\dagger X,&
 S_{vx}&=Q^\dagger Z_X,\\
 H_{vx}&=Q^\dagger z_\psi(HX),&
 H_{vv}&=Q^\dagger z_\psi(HV).
 \end{aligned}
 \label{eq:lr-blocks}
\end{equation}
We contract $H$ directly and symmetrize $H_{vv}\gets(H_{vv}+H_{vv}^\dagger)/2$ to remove roundoff asymmetry. Only the diagonal of $hX^\dagger HX$ is needed.

\subsection{Constrained coefficient sweeps}

Starting from $c_i=1$ and $C=0$, we perform two Gauss--Seidel sweeps over $i=1,\ldots,M$ at fixed $X$ and $V$. At step $i$, we vary only $c_i$ and $C_{:i}$, imposing unit norm and orthogonality to the other trial orbitals. For $j<i$ we use the coefficients just updated in this sweep. For $j>i$ we use those from the start of the sweep. The second sweep lets the early orbitals respond to changes made later in the first sweep.

\emph{Preserving the original orbital in the basis.}
In the local basis $A_i=[\psi_i,V]$, Eq.~\eqref{eq:scf-lrrap-orbital} reads $\widetilde\psi_i=A_i\boldsymbol\xi_i$ with $\boldsymbol\xi_i=(c_i,C_{1i},\ldots,C_{mi})^{\mathsf T}$. With $n_i=\|\psi_i\|_h=\sqrt{(S_{xx})_{ii}}$, the local overlap and Hamiltonian matrices are
\[
 \begin{aligned}
 \mathsf S_i&=hA_i^\dagger A_i=
 \begin{pmatrix} n_i^2 &(S_{vx})_{:i}^\dagger\\(S_{vx})_{:i}&I_m \end{pmatrix},\\
 \mathsf H_i&=hA_i^\dagger H A_i=
 \begin{pmatrix} \epsilon_i n_i^2 &(H_{vx})_{:i}^\dagger\\(H_{vx})_{:i}&H_{vv} \end{pmatrix}.
 \end{aligned}
\]
If $V$ nearly spans $\psi_i$, the columns of $A_i$ are nearly dependent. Setting $u_i=\psi_i/n_i$ and $\mathbf b_i=(S_{vx})_{:i}/n_i$, the orthogonalized directions $V-u_i\mathbf b_i^\dagger$ have Gram matrix $I_m-\mathbf b_i\mathbf b_i^\dagger$. Collecting its retained eigenvalues and eigenvectors in $\Lambda_+$ and $E_+$ and setting $F=E_+\Lambda_+^{-1/2}$ gives the basis change
\begin{equation}
 W_i=\begin{pmatrix}
 1/n_i&-\mathbf b_i^\dagger F/n_i\\0&F
 \end{pmatrix},
 \qquad W_i^\dagger\mathsf S_iW_i=I ,
 \label{eq:lrrap-local-orthogonalizer}
\end{equation}
which removes nearly dependent directions while preserving $u_i$ as the first column of the orthonormal basis $A_iW_i$.

\emph{Orthogonality to the other trial orbitals.}
Collect the current trial orbitals as the columns of $[X,V]\Xi$, where
\[
 \Xi=\begin{pmatrix}\operatorname{diag}(c_1,\ldots,c_M)\\ C\end{pmatrix}
\]
holds $c_i$ in row $i$ and $C_{:i}$ in the last $m$ rows of column $i$. A unit-norm candidate $A_iW_i\mathbf a$ ($\|\mathbf a\|_2=1$) has overlaps $\Omega_i\mathbf a$ with the other trial orbitals $[X,V]\Xi_{:,-i}$, where
\begin{equation}
 \Omega_i=\Xi_{:,-i}^\dagger\bigl(h[X,V]^\dagger A_i\bigr)W_i
 =\Xi_{:,-i}^\dagger
 \begin{pmatrix}
 (S_{xx})_{:i}&S_{vx}^\dagger\\
 (S_{vx})_{:i}&I_m
 \end{pmatrix} W_i .
 \label{eq:lr-constraints}
\end{equation}
Orthogonality to the other trial orbitals thus becomes $\Omega_i\mathbf a=0$, which depends only on the current coefficients and the previously calculated overlaps.

\emph{Retaining the current direction and updating coefficients.}
Let $\mathbf a_i$ be the normalized vector along $W_i^\dagger\mathsf S_i\boldsymbol\xi_i$. In finite precision, small overlap errors can violate $\Omega_i\mathbf a_i=0$. To keep the current orbital feasible, we use a full SVD to find an orthonormal basis $N_i$ for the numerical right null space of $\Omega_i(I-\mathbf a_i\mathbf a_i^\dagger)$. This matrix annihilates $\mathbf a_i$ and equals $\Omega_i$ when the trial orbitals are orthonormal. Otherwise, retaining the current direction can leave small overlaps with the other orbitals. With $D_i=W_iN_i$, minimizing the Rayleigh quotient in the orthonormal basis $A_iD_i$ gives the lowest eigenpair
\begin{equation}
 (D_i^\dagger\mathsf H_iD_i)\boldsymbol\beta_i
 =\widetilde\epsilon_i\boldsymbol\beta_i,\qquad
 \boldsymbol\xi_i=D_i\boldsymbol\beta_i .
 \label{eq:lrrap-feasible}
\end{equation}
If the overlap $\gamma_i=(\mathsf S_i\boldsymbol\xi_i)_1$ with $\psi_i$ satisfies $|\gamma_i|>\delta_{\rm ph}$, we align the phase by multiplying $\boldsymbol\xi_i$ by $\gamma_i^*/|\gamma_i|$. We then update column $i$ of $\Xi$ with $c_i$ and $C_{:i}$ before proceeding to the next orbital. In exact arithmetic with orthonormal trial orbitals, the current orbital remains feasible at every step. The sum of the $M$ Rayleigh quotients therefore cannot increase during a sweep. This argument applies before rounding, the Green step, and the density update.

\subsection{Reconstruction, Green fixed-point step, and scaling}

After both sweeps, we evaluate $\widetilde\epsilon_i=\boldsymbol\xi_i^\dagger\mathsf H_i\boldsymbol\xi_i$ from the final coefficients. We reshape the blocks of $z=Q C_{:i}$ into $r_{q-1}\times2\times r_q$ tensors $\delta G_q$. The stored correction $\sqrt h\,\mathcal T(z)$ has an exact QTT representation with bond dimensions at most $2r_q$ and cores
\begin{equation}
 \widetilde G_1=\begin{pmatrix}\delta G_1&U_1\end{pmatrix},
 \qquad
 \widetilde G_q=\begin{pmatrix}V_q&0\\\delta G_q&U_q\end{pmatrix}\quad(1<q<R),
 \qquad
 \widetilde G_R=\begin{pmatrix}V_R\\\delta G_R\end{pmatrix}.
 \label{eq:lr-reconstruct}
\end{equation}
Expanding the matrix product selects exactly one $\delta G_q$ flanked by $U$ cores on the left and $V$ cores on the right, reproducing $\sqrt h\sum_{q=1}^R\mathcal T_q(\delta G_q)$ from Eq.~\eqref{eq:lr-local-variation}. We add $c_i\psi_i$ and $\mathcal T(z)$ in a common QR basis, round in the grid norm subject to $\chi_{\rm cut}$, and normalize to obtain $\psi_i^{\rm rec}$. The Green fixed-point step (Eq.~\eqref{eq:scf-green-orbital}) then forms $(\mu+\widetilde\epsilon_i-v^{(n)})\psi_i^{\rm rec}$ (by direct QTCI sampling or two-site variational fitting with a shared potential) and applies $\mathcal G_\mu$ by zip-up contraction, which can move the orbital outside the trial space. Finally, we normalize the resulting orbitals, apply symmetric orthogonalization if $\|S-I\|_F\ge10^{-8}$, and diagonalize $H_n$ in their span.

\emph{Computational scaling.}
Let $\chi_{\max}=\max_{i,q}r_q^{(i)}$. For bounded operator ranks and comparable intermediate bond dimensions, projecting the $M$ orbitals and their preconditioned residuals costs $O(M\chi_{\max}^3\log N)$. Each tangent coordinate vector has $2\sum_{q=1}^R r_{q-1}r_q=O(\chi_{\max}^2\log N)$ entries. The thin SVD and the coordinate products for $S_{vx}$, $H_{vx}$, and $H_{vv}$ therefore cost $O(M^2\chi_{\max}^2\log N)$ once the projected coordinates are available. We compute $S_{xx}$ separately by contracting the input orbitals.

We construct each $W_i$ once and reuse it in both sweeps. If the Gram matrix has $k_i-1$ retained eigenvalues, $W_i$ has $k_i\le m+1$ columns, including the direction of the original orbital. At each update, the constraint matrix $\Omega_i(I-\mathbf a_i\mathbf a_i^\dagger)$ has $M-1$ rows and $k_i$ columns. Its numerical nullity sets the dimension of the reduced eigenproblem in Eq.~\eqref{eq:lrrap-feasible}. When $m$ grows in proportion to $M$, the dense coefficient calculations cost at most $O(M^4)$ per sweep.

\medskip
\noindent\begin{minipage}{\linewidth}
\small\raggedright
\setlength{\parskip}{1pt}
\hrule\smallskip
\noindent\textbf{Algorithm 1.} Fixed-Hamiltonian orbital update at SCF iteration $n$\par
\smallskip\hrule\smallskip
\noindent\textit{Input.} Orbitals $X=[\psi_1,\ldots,\psi_M]$, Hamiltonian $H_n$, and shifted kinetic preconditioner $\mathcal G_\mu$.\par
\smallskip
\noindent\emph{1. Construct the shared directions.} Evaluate Rayleigh quotients $\epsilon_i$ and residual norms (Eq.~\eqref{eq:scf-orbital-residual}).\par
\noindent Round a copy of $\psi_\ell$ with $\ell=1+[(n-1)\bmod M]$ and compute its canonical cores $U_q,V_q$.\par
\noindent Project $X$ and the preconditioned residuals using Eqs.~\eqref{eq:lr-environments}--\eqref{eq:lr-project} and Eq.~\eqref{eq:scf-green-direction} to obtain $Z_X$ and $Z_{\rm res}$.\par
\noindent Form $Q$ from the retained left singular vectors of a column-scaled copy of $[Z_X,Z_{\rm res}]$. Set $d_\alpha=\mathcal T(Q_{:\alpha})$ and $V=[d_1,\ldots,d_m]$.\par
\noindent Compute the reduced blocks in Eq.~\eqref{eq:lr-blocks} and local matrices $\mathsf S_i,\mathsf H_i,W_i$ (Eq.~\eqref{eq:lrrap-local-orthogonalizer}) for $A_i=[\psi_i,V]$.\par
\smallskip
\noindent\emph{2. Update coefficients at fixed $X,V$.} Initialize $\Xi$ with $c_i=1$ and $C=0$.\par
\noindent\textbf{for} sweep $=1,2$ \textbf{do}\par
\noindent\quad\textbf{for} $i=1,\ldots,M$ \textbf{do}\par
\noindent\qquad Form $\Omega_i$ from the current $\Xi$ (Eq.~\eqref{eq:lr-constraints}) and set $\mathbf a_i=\operatorname{normalize}(W_i^\dagger\mathsf S_i\boldsymbol\xi_i)$.\par
\noindent\qquad Use a full SVD to find an orthonormal basis $N_i$ for the numerical right null space of $\Omega_i(I-\mathbf a_i\mathbf a_i^\dagger)$. Set $D_i=W_iN_i$.\par
\noindent\qquad Solve Eq.~\eqref{eq:lrrap-feasible} for the lowest eigenpair. Align the phase if $|\gamma_i|>\delta_{\rm ph}$. Update column $i$ of $\Xi$ before the next orbital.\par
\smallskip
\noindent\emph{3. Reconstruct and rotate.} For each $i$, evaluate $\widetilde\epsilon_i=\boldsymbol\xi_i^\dagger\mathsf H_i\boldsymbol\xi_i$ before rounding.\par
\noindent Reconstruct $\widetilde\psi_i=c_i\psi_i+\mathcal T(Q C_{:i})$ (Eq.~\eqref{eq:lr-reconstruct}), round, and normalize to obtain $\psi_i^{\rm rec}$.\par
\noindent Apply the Green fixed-point step (Eq.~\eqref{eq:scf-green-orbital}) to $\psi_i^{\rm rec}$ with $\widetilde\epsilon_i$ and normalize the columns of $Y=[y_1,\ldots,y_M]$.\par
\noindent Set $S=hY^\dagger Y$. \textbf{If} $\|S-I\|_F\ge10^{-8}$, set $Y\gets YS^{-1/2}$.\par
\noindent Diagonalize $H_n$ in the span of $Y$ (selecting occupations by subspace overlap if the Fermi gap is unresolved, Appendix~\ref{app:benchmark-params}).\par
\noindent\textbf{return} the rotated and compressed orbitals.\par
\smallskip\hrule
\end{minipage}

\section{Details of the \texorpdfstring{$\mathrm{H}_{100}$} chain}
\label{app:benchmark-params}

This appendix collects the periodic operators, SCF setup and parameters, grid-refinement and orbital diagnostics, and operator-application benchmarks for the periodic $\mathrm{H}_{100}$ chain (Sec.~\ref{subsec:h100-chain-scf}).

\subsection{Periodic operators}
\label{app:periodic-operators}

Translational symmetry simplifies both the periodic interaction and the shifted kinetic preconditioner: each kernel depends only on the separation modulo the cell length $L$, so a single column determines the entire operator.

\emph{Periodic soft-Coulomb interaction.} For a displacement $x$ reduced to $[-L/2,L/2)$, we define $r_{\rm sc}=\sqrt{1+x^2}$ and $t=r_{\rm sc}/L$. Pairing opposite images in the regularized periodic image sum cancels the odd Legendre terms, and summing the remaining powers over image number yields
\begin{equation}
 W(x)\simeq \frac{1}{r_{\rm sc}}+\frac{2}{L}\sum_{k=1}^{28}P_{2k}(x/r_{\rm sc})t^{2k}\zeta(2k+1),
 \label{eq:ks-periodized-legendre}
\end{equation}
where $P_{2k}$ is the Legendre polynomial of degree $2k$. Because $|P_{2k}(x/r_{\rm sc})|\le1$, a geometric series bounds the omitted tail by $2\zeta(59)t^{58}/[L(1-t^2)]<2.4\times10^{-20}$ in atomic units throughout the cell.

\emph{Local exchange and correlation for the chain.} For the spin-unpolarized 1D gas with $w(x)=1/\sqrt{1+x^2}$, writing $b=\pi\rho$ and $F_0(b)=\int_0^b K_0(y)\,dy$ (with modified Bessel functions $K_0,K_1$ of the second kind) gives the exchange energy per unit length $e_{\rm x}(\rho)=-[bF_0(b)-1+bK_1(b)]/\pi^2$ and exchange potential $v_{\rm x}(\rho)=-F_0(b)/\pi$. We combine this exchange with the correlation parametrization of Helbig \emph{et al.}~\cite{helbig2011}.

\emph{Shifted kinetic preconditioner on a periodic grid.} For $\mu>0$ and $d=(j-\ell)\bmod N$, the matrix elements of $\mathcal G_\mu=(T_{\rm FD2}+\mu I)^{-1}$ are
\begin{align}
 (\mathcal G_\mu)_{j\ell}&=\frac{h^2\bigl(e^{-\gamma d}+e^{-\gamma(N-d)}\bigr)}{\sinh\gamma\,\bigl(1-e^{-\gamma N}\bigr)},\notag\\
 \gamma&=2\operatorname{arsinh}\!\left(h\sqrt{\mu/2}\right),
 \label{eq:scf-exact-green-kernel}
\end{align}
where $\cosh\gamma=1+\mu h^2$. Each exponential factorizes over the bits $d_q$ of $d=\sum_q 2^{q-1}d_q$, so their sum has QTT bond dimension at most two. Passing the borrow in $j-\ell$ between neighboring bits via a two-state index yields an exact circulant QTTO with bond dimensions at most four in $O(R)$ operations~\cite{kazeev2012}.

\subsection{SCF setup, parameters, and occupation selection}

We initialize the orbitals by multiplying distinct Fourier modes by a common periodic envelope and orthonormalizing the resulting functions.

When the gap at the Fermi level is unresolved, small shifts in the subspace eigenvalues $\epsilon^{\rm sub}_i$ can change which states are occupied. We group the highest occupied and lowest unoccupied states with their neighbors, adding states below the pair and then above it while the energy span remains within $\delta_{\rm gap}$. To limit abrupt changes in density, we choose the occupied combinations within this group that maximize overlap with the occupied subspace at the start of the iteration. We then diagonalize $H_n$ separately in the occupied and unoccupied subspaces. Table~\ref{tab:app-h100-params} lists the threshold for resolving the gap, the SCF parameters, and the acceptance criteria used in Sec.~\ref{subsubsec:scf-verification}.

\emph{Dense-grid reference solver.} The independent dense reference uses the same periodic FD2 Hamiltonian, 1D soft-Coulomb LDA Hermite table, initial orbitals, dielectric-preconditioned Anderson mixing, and canonical verification criteria (with zero kinetic rounding tolerance), but orthogonalizes the orbitals and preconditioned residuals directly on the full grid without tangent-space projection or QTT compression.

\begin{table}[!htbp]
\caption{SCF parameters and acceptance criteria for periodic $\mathrm{H}_{100}$ (4 Julia threads, 1 BLAS thread). SVD and Gram cutoffs are listed as (relative, absolute). For Anderson mixing, $B$ is the Gram matrix of screened density corrections and $e_{\min}$ is the smallest previous density residual since the last restart.}
\label{tab:app-h100-params}
\small
\renewcommand{\arraystretch}{1.06}
\begin{ruledtabular}
\begin{tabular}{@{}p{.30\linewidth}p{.66\linewidth}@{}}
Quantity & Value or criterion \\
\hline
\multicolumn{2}{@{}l}{\emph{Model and initial orbitals}}\\
Cell and grid & $L=400\,a_0$, $a=4\,a_0$, $Z_A=1$, $N=2^R$, $R=16,18,20,22$, $h=L/N$ \\
Hamiltonian & Periodic FD2 (Eq.~\eqref{eq:ks-periodic-kinetic}), 1D soft-Coulomb LDA (2048-point Hermite table) \\
Orbitals and occupations & $M=56$, $f_i=2$ for $i\le50$ and $0$ otherwise. Initial Fourier indices are $0,+1,-1,\ldots,+27,-27,+28$. \\
Common envelope at $x=jh$ & $\exp[0.5\cos(2\pi x/a)+0.005\cos(2\pi x/L)+0.003\sin(6\pi x/L)]$ \\
\hline
\multicolumn{2}{@{}l}{\emph{Orbital update at fixed density}}\\
Per SCF iteration & One LRRAP update (two coefficient sweeps) and one Green fixed-point step with $\mu=13.61$~eV ($0.5$~Ha) \\
Reference orbital and thresholds & Grid-norm tolerance $10^{-8}$, $\chi_{\rm cut}=64$. Column scaling and phase alignment use $\delta_{\rm col}=10^{-14}$ and $\delta_{\rm ph}=10^{-12}$, respectively. \\
SVD and Gram cutoffs & $(10^{-7},10^{-12})$ for the tangent SVD, $(10^{-10},10^{-12})$ for the constraint SVD, $(10^{-8},10^{-13})$ for the eigenvalues of $I_m-\mathbf b_i\mathbf b_i^\dagger$ \\
Unresolved Fermi-level gap & $\epsilon^{\rm sub}_{51}-\epsilon^{\rm sub}_{50}\le\delta_{\rm gap}=\max(0.02721~\mathrm{eV},2\|\mathcal R_{50}\|_h,2\|\mathcal R_{51}\|_h)$ with pre-update residuals ($0.02721~\mathrm{eV}\simeq10^{-3}~\mathrm{Ha}$) \\
\hline
\multicolumn{2}{@{}l}{\emph{QTT representation during SCF}}\\
Rounding tolerance & $10^{-12}$ for orbitals, storage, and algebraic operations \\
Fit tolerances & $5\times10^{-9}$ for the local field and density, $10^{-9}$ for the kernel, $5\times10^{-8}$ for $e_{\rm xc}$, $10^{-8}$ for the external potential, Green right-hand side, and mixing \\
Bond-dimension cutoffs $\chi_{\rm cut}$ & 64 for orbitals, intermediate tensors, the Hartree potential, and $v[\rho]$, 32 for $v_{\rm ion}$, 16 for the kernel, and 72 for the density and $e_{\rm xc}$ \\
\hline
\multicolumn{2}{@{}l}{\emph{Dielectric preconditioning and Anderson mixing ($\eta_1=0.7$)}}\\
Screening (Eq.~\eqref{eq:scf-dielectric}) & $s_0=0.0735\,(\mathrm{eV}\,a_0)^{-1}$ [$2\,(\mathrm{Ha}\,a_0)^{-1}$], CG tolerance $10^{-4}$, at most 40 iterations \\
History and regularization & Up to five pairs. Add $10^{-6}\max_k B_{kk}+10^{-20}$ to each diagonal entry of $B$. \\
Current pair only & Fewer than three pairs, a nonfinite weight, or $\max_k |a_k|\ge5$ \\
Restart and mixing parameter & If $e_n>1.5\min(e_{n-1},e_{\min})$, discard previous pairs and set $\eta_n\gets\max(\eta_n/2,\eta_1/16)$. Otherwise, if $e_n<e_{n-1}/2$, set $\eta_n\gets\min(1.2\eta_n,\eta_1)$. \\
\hline
\multicolumn{2}{@{}l}{\emph{Independent verification of stored canonical orbitals}}\\
Reconstruction tolerances & $10^{-9}$ for the local field, $10^{-11}$ for the density and $e_{\rm xc}$, $10^{-13}$ for $v_{\rm ion}$, the kernel, and algebraic operations, with unchanged bond cutoffs \\
QTCI fit of each orbital residual & Relative tolerance $10^{-4}$, $\chi_{\rm cut}=64$ \\
Energy, density, orthogonality, and charge & $\varepsilon_E=1.36\times10^{-4}$~eV per cell ($5\times10^{-6}$~Ha), $\varepsilon_\rho=10^{-6}$. Orthogonality and electron-number errors must each be below $10^{-6}$. \\
Occupied orbital residuals & The maximum in Eq.~\eqref{eq:scf-saved-residual} plus the kinetic rounding tolerance ($8.16\times10^{-7}$~eV for QuanticsKS, zero for dense SCF) must be below $8.16\times10^{-3}$~eV ($3\times10^{-4}$~Ha). \\
\end{tabular}
\end{ruledtabular}
\end{table}

\subsection{Grid refinement, bond dimensions, and equilibrium orbitals}
\label{app:chain-grid}

\emph{Grid convergence and residuals.} The differences in dense SCF energy per cell between successive grids in Table~\ref{tab:chain-refinement} decrease quadratically with $h$, as expected for FD2. On the finest grid, the energy difference between QuanticsKS and dense SCF is much smaller than the change due to the last grid refinement. Near cancellation between the kinetic ($-3.35\times10^{-6}$~eV/cell) and ionic ($+3.37\times10^{-6}$~eV/cell) deviations contributes to this close agreement.

The largest residual norm among the occupied orbitals increases under grid refinement at fixed rounding and interpolation tolerances. Even a small orbital error can have a large second difference if it oscillates on the scale of the grid spacing. The bound $\|T_{\rm FD2}\delta\psi\|_h\le(2/h^2)\|\delta\psi\|_h$ makes this sensitivity to the grid spacing explicit. The QTT and full-grid evaluations give nearly identical values for this maximum.

To isolate the effect of the potential fit, we held the converged density and orbitals fixed on the finest grid. Increasing the bond-dimension cutoff substantially reduced the largest pointwise error in the potential. For both fits and the unfitted potential, the largest orbital residual was unchanged to the precision reported in Table~\ref{tab:chain-refinement}. Because this check holds the converged density and orbitals fixed, it isolates post-convergence potential-evaluation error rather than the effect of potential truncation during SCF.

\begin{table}[!htbp]
\caption{Grid refinement for periodic $\mathrm{H}_{100}$ ($R=16,18,20,22$ in order). Residuals are maxima of $\|\mathcal R_i\|_h$ over the 50 occupied orbitals. The determinant infidelity~\cite{plasser2016} compares QuanticsKS with dense SCF. For the potential fits, we fix the converged $R=22$ density and orbitals and use $\varepsilon_{\rm TCI}=5\times10^{-9}$.}
\label{tab:chain-refinement}
\small
\renewcommand{\arraystretch}{1.08}
\begin{ruledtabular}
\begin{tabular}{@{}p{.46\linewidth}p{.50\linewidth}@{}}
Quantity & Result \\
\hline
$|\Delta E_{\rm dense}|$ per cell between successive grids & $3.46\times10^{-4},\ 2.16\times10^{-5},\ 1.35\times10^{-6}$~eV \\
QuanticsKS energy error per cell at $R=22$ & $5.66\times10^{-10}$~eV relative to dense SCF (direct sampling) \\
Closed-shell Slater-determinant infidelity $1-F_{\rm KS}$ & $1.85\times10^{-10},\ 1.35\times10^{-9},\ 2.96\times10^{-10}$, and $ 1.09\times10^{-9}$ \\
Full-grid residual, coarsest and finest grids & $8.62\times10^{-6}$ and $2.22\times10^{-3}$~eV \\
QTT versus full-grid residual & Relative difference at most $0.04\%$ on all grids \\
\hline
Potential fit $(\chi_{\rm cut},\chi)$ & $(64,64)$ and $(128,125)$ \\
Maximum pointwise potential error, respectively & $2.08\times10^{-6}$ and $1.37\times10^{-7}$~eV \\
Residual with either fit or unfitted potential & $2.223\times10^{-3}$~eV (orbital \#48) \\
\hline
Largest mean $r_q$ across bonds, range over grids & $41.5$--$43.1$ at iteration 2, $31.6$--$31.8$ at convergence \\
Bond with the largest mean at convergence & $q=11,13,15,17$, all at $2^qh=12.5\,a_0$ \\
Individual occupied orbitals at convergence & $\chi_i\le36<\chi_{\rm cut}=64$ \\
\end{tabular}
\end{ruledtabular}
\end{table}

\begin{figure}[!htbp]
\centering
\includegraphics[width=.84\textwidth]{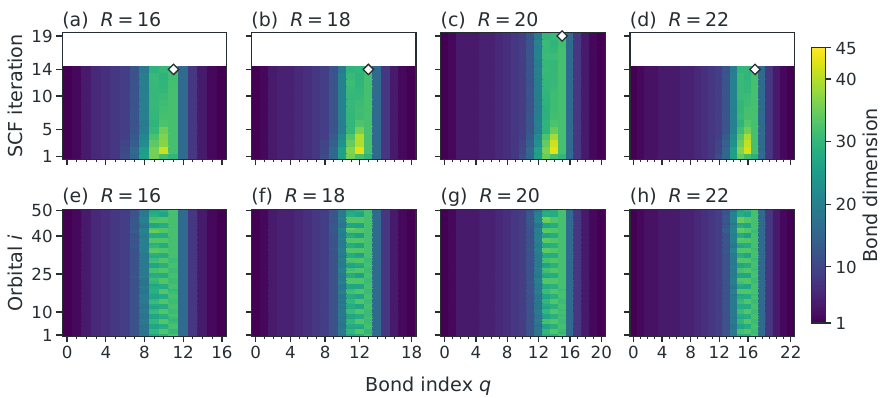}
\caption{Bond dimensions of the 50 occupied QuanticsKS orbitals during the SCF iterations and at convergence. Bond $q$ follows bit $q$ in least-significant-bit-first order, with $r_0=r_R=1$. (a)--(d) Mean bond dimension across orbitals at each bond and iteration. White diamonds locate its maximum over bonds at convergence. Later rows are blank. (e)--(h) Bond dimensions of the converged orbitals, ordered by energy. All panels use the same color scale.}
\label{fig:h100-scf-bond-heatmaps}
\end{figure}

\emph{Bond-dimension profiles.} At each SCF iteration, we average the bond dimension $r_q$ over the occupied orbitals at each bond $q$. In Fig.~\ref{fig:h100-scf-bond-heatmaps}(a)--(d), the largest of these averages occurs early in the calculation and decreases as the orbitals converge. At SCF convergence, the peak shifts to higher bond indices as the grid is refined. The peak positions in Table~\ref{tab:chain-refinement} all correspond to the same physical length scale $2^qh$ because the increase in $2^q$ exactly offsets the decrease in $h$. The individual profiles in Fig.~\ref{fig:h100-scf-bond-heatmaps}(e)--(h) show that every occupied orbital lies below the bond-dimension cutoff at convergence.

\begin{figure}[!htbp]
\centering
\includegraphics[width=0.58\textwidth]{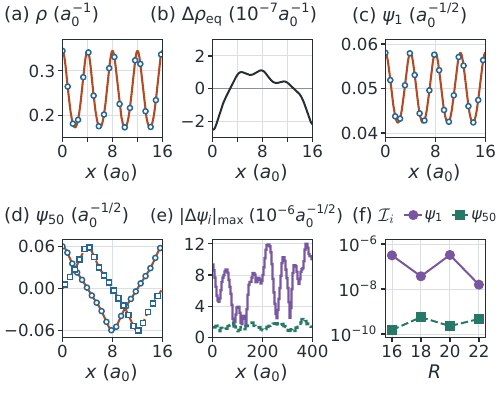}
\caption{Equilibrium density and occupied orbitals of periodic $\mathrm{H}_{100}$. (a) Dense (orange line) and QuanticsKS (blue circles) densities at $R=22$ over four nuclear spacings. Ticks mark the nuclei. (b) Signed density difference $\Delta\rho_{\rm eq}=\rho-\rho^{\rm ref}$ over the same interval. (c) Real part of $\psi_1$. (d) Real (solid line and circles) and imaginary (dashed line and squares) parts of $\psi_{50}$. We choose the relative phase so that the full-cell overlap is real and positive. We then choose a common phase so that the dense-grid orbital is real and positive at $x=0$. (e) Maximum absolute orbital difference in each $4\,a_0$ interval across the full $400\,a_0$ cell at $R=22$. (f) Full-cell orbital infidelities on all four grids for $\psi_1$ (purple) and $\psi_{50}$ (green).}
\label{fig:h100-scf-orbitals}
\end{figure}

\emph{Density and occupied orbitals.} A unitary rotation among equally occupied orbitals leaves the density unchanged. To assess agreement beyond the density, we compare $\psi_1$ and $\psi_{50}$ with their dense counterparts on each grid. The spatial error profiles in Fig.~\ref{fig:h100-scf-orbitals}(e) show close agreement throughout the cell on the finest grid. The full-cell infidelities in Fig.~\ref{fig:h100-scf-orbitals}(f) are small on all four grids.

We also compare the occupied subspaces using the closed-shell Slater-determinant infidelity $1-F_{\rm KS}$. Let $\sigma_j$ be the singular values of the grid-weighted overlap matrix between the orthonormal occupied bases of QuanticsKS and dense SCF. For a closed shell, $F_{\rm KS}=\prod_{j=1}^{M_{\rm occ}}\sigma_j^4$ because the two spin channels contribute identical determinants and the fidelity is the squared overlap. This measure is invariant under rotations within either occupied subspace. The small determinant infidelities in Table~\ref{tab:chain-refinement} indicate close agreement between the occupied subspaces on every grid.

\subsection{Cost of operator application and SCF iterations}
\label{app:chain-cost}

\begin{figure}[!htbp]
\centering
\includegraphics[width=0.95\textwidth]{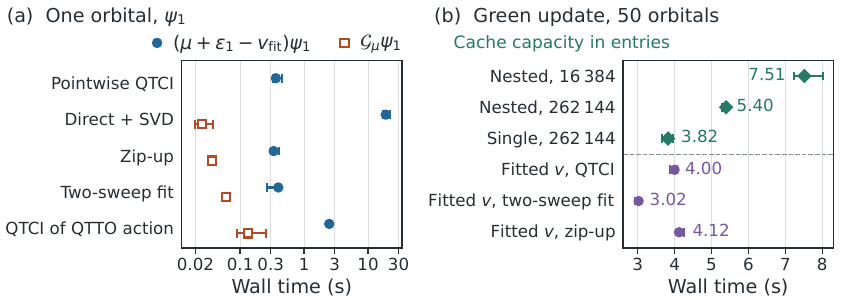}
\caption{Operator application for periodic $\mathrm{H}_{100}$ at $R=22$. Symbols give medians and bars span the observed range. (a) Wall time to apply $\mathcal G_\mu$ ($\chi=4$) or form $(\mu+\epsilon_i-v_{\rm fit})\psi_i$ with a fitted potential ($\chi=64$) for one orbital ($\chi=32$), excluding prefactor construction. For all methods, the relative errors on the full grid are at most $10^{-11}$ for the preconditioner and $10^{-7}$ for the local source. (b) Time for one Green fixed-point step over all 50 occupied orbitals. Direct sampling stores up to $16\,384$ or $262\,144$ values of each potential component (Nested) or up to $262\,144$ values of the combined source (Single). The other three methods use the same fitted potential $v_{\rm fit}$.}
\label{fig:h100-tensor-operations}
\end{figure}

The cost of direct contraction depends on the size of the intermediate QTT. In Fig.~\ref{fig:h100-tensor-operations}(a), direct contraction followed by SVD is fastest for the shifted kinetic preconditioner, whose bond dimensions are small. For the local source $(\mu+\epsilon_i-v_{\rm fit})\psi_i$, the larger bonds of the fitted potential make direct contraction costly. Zip-up contraction, pointwise QTCI, and two-site variational fitting avoid storing the full product and take comparable times. Sampling the general QTTO action by QTCI is slower because each sample requires a tensor contraction.

Reusing previously sampled values of the potential components reduces the time spent evaluating them at the same grid points. The timings in Fig.~\ref{fig:h100-tensor-operations}(b) show a further reduction when we store values of the combined source. For the complete step over all occupied orbitals, two-site variational fitting with a shared potential gives the shortest median time.

\emph{Total SCF time.} Whether reusing the fitted potential saves time depends on the grid spacing. On the finer grids in Table~\ref{tab:h100-same-node-scf}, direct sampling and variational fitting required the same number of iterations. Because absolute runtimes can vary across separate cluster allocations (as seen between the two $R=22$ dense runs in Table~\ref{tab:h100-scf-verification} and the separate fitted runs at $R=22$), each direct comparison is performed sequentially on the same node. Reusing the fitted potential reduced the total wall time with a modest increase in peak memory. On the coarser grids, we could retain all values obtained by direct sampling. With the fitted potential, Anderson mixing restarted, and the additional iterations made the calculation slower overall.

\begin{table}[!htbp]
\caption{Periodic $\mathrm{H}_{100}$ SCF runs performed sequentially on the same node. Each pair compares direct QTCI sampling with two-site variational fitting using a shared potential (direct / fitted). The fitted $R=22$ run is independent of the $18.56$-min run in the main text.}
\label{tab:h100-same-node-scf}
\centering
\begin{ruledtabular}
{\footnotesize
\begin{tabular}{@{}rccc@{}}
$R$ & Wall time (min) & Peak RSS (GiB) & SCF iterations \\
\hline
16 & $10.82$ / $12.85$ & $3.55$ / $3.82$ & $14$ / $19$ \\
18 & $11.32$ / $14.89$ & $3.53$ / $3.85$ & $14$ / $20$ \\
20 & $35.54$ / $16.00$ & $3.86$ / $3.88$ & $19$ / $19$ \\
22 & $29.01$ / $14.25$ & $3.73$ / $4.04$ & $14$ / $14$ \\
\end{tabular}}
\end{ruledtabular}
\end{table}

\section{Real-time propagation of isolated \texorpdfstring{$\mathrm{H}_2$}{H2}}
\label{app:propagator-details}

For both drives in isolated $\mathrm{H}_2$, we impose zero exterior boundary conditions on the eighth-order finite-difference kinetic operator and, under strong driving, absorb outgoing density near the box edges to suppress reflections. Table~\ref{tab:app-h2-params} summarizes the physical and numerical propagation parameters.

\subsection{Open boundaries and the phase-bounded kinetic half-step}

\emph{Open boundaries.} With $\psi(j)$ set to zero outside the box, the FD8 kinetic operator shared with Octopus is
\begin{equation}
 (T_{\rm FD8}\psi)(j)=-\frac{1}{2h^2}\sum_{k=-4}^4 c_{|k|}\psi(j+k),\qquad
 (c_0,\ldots,c_4)=(-205/72,8/5,-1/5,8/315,-1/560).
 \label{eq:method-open-kinetic}
\end{equation}
To evaluate kinetic energies without subtracting nearly equal $O(h^{-2})$ terms, we rewrite $T_{\rm FD8}$ in positive-definite factored form using first differences. Let $J$ append $N$ zeros to an orbital on $N$ grid points, and let $D=S_+-I$ and $\mathcal L=D^\dagger D$ act on the zero-extended periodic grid,
\begin{equation}
 T_{\rm FD8}=\frac{J^\dagger D^\dagger m(\mathcal L)D J}{2h^2},\qquad m(z)=1+\frac{z}{12}+\frac{z^2}{90}+\frac{z^3}{560}.
 \label{eq:method-fd8-metric}
\end{equation}

\emph{Phase-bounded kinetic half-step.} Refining the grid increases the kinetic spectral radius as $h^{-2}$, causing standard rational approximants at fixed $\Delta t$ to fold high-energy phases onto low-energy modes. To bound the phase advance while preserving fourth-order low-energy accuracy, for $\tau=\Delta t/2>0$ and $T=T_{\rm FD8}$ we define
\begin{align}
 \mathcal A(x)&=1+\frac{\sqrt3}{2}x+\frac34 x^2+\frac{5\sqrt3}{12}x^3+\frac{11}{16}x^4,\qquad
 \mathcal B(x)=\frac{\mathcal A(x)-1}{\sqrt3},\label{eq:method-phase-bounded-poly}\\
 U_T(\tau)&=\frac{\mathcal A(\tau T)-i\mathcal B(\tau T)}{\mathcal A(\tau T)+i\mathcal B(\tau T)}
 \label{eq:method-kinetic-phase}\\
 &=w_0I+\sum_{\nu=1}^4 w_\nu(I+\sigma_\nu T)^{-1}.\label{eq:method-partial-fractions}
\end{align}
For every kinetic eigenvalue $\lambda\ge0$, the numerator and denominator are complex conjugates, so $U_T(\tau)$ is unitary. At small $x=\tau\lambda$, the phase $2\arctan[\mathcal B(x)/\mathcal A(x)]$ agrees with $x$ through fourth order, while for all $x>0$ it increases monotonically and remains strictly below $\pi/3$ because $\mathcal B(x)/\mathcal A(x)<1/\sqrt3$. Over two kinetic half-steps the free kinetic phase stays below $2\pi/3$ on every grid.

In the partial-fraction expansion Eq.~\eqref{eq:method-partial-fractions}, each zero $z_\nu$ of $\mathcal Q(x)=\mathcal A(x)+i\mathcal B(x)$ determines a shift $\sigma_\nu=-\tau/z_\nu$ and weight $w_\nu=-(1-w_0)/[z_\nu \mathcal Q'(z_\nu)]$, where $w_0=(1-i/\sqrt3)/(1+i/\sqrt3)$. For each $\sigma_\nu$, we first construct the infinite-grid inverse by solving $p(\beta)=-2h^2/\sigma_\nu$ with $p(z)=z m(z)$. Each of the four roots contributes $h^2 e^{-\gamma|j-\ell|}/[\sigma_\nu p'(\beta)\sinh\gamma]$, where $2-2\cosh\gamma=\beta$ and $\operatorname{Re}\gamma>0$. Because $T_{\rm FD8}$ couples the interior only to four exterior points on each side, adding a homogeneous solution determined by an $8\times8$ linear system enforces zero exterior values for each shift. All $4\times4$ decaying modes in both directions act in a single QTT sweep, increasing each internal bond dimension by $4\times4\times2=32$ before rounding.

\subsection{Local phases, absorption, orbital rounding, and parameters}
\label{app:h2-local-phases}
\emph{Kick and absorption.} Writing $x_j=x_0+h\sum_q 2^{q-1}s_q$ gives an exact diagonal position QTTO of bond dimension two, and the impulsive kick phase $e^{i\kappa x_j}=e^{i\kappa x_0}\prod_q e^{i\kappa h 2^{q-1}s_q}$ leaves orbital bond dimensions unchanged (multiplying each core slice $G_q(1)$ by $e^{i\kappa h 2^{q-1}}$ and the orbital by $e^{i\kappa x_0}$). For HHG, we apply the same half-step absorption factor before and after each Trotter step,
\begin{equation}
 a(x)=e^{-\Delta t\,\Gamma(x)/2},\qquad \Gamma(x)=\Gamma_0\left[\frac{\max(|x|-x_{\rm on},0)}{L/2-x_{\rm on}}\right]^4.
 \label{eq:method-cap}
\end{equation}
Since $a=1$ in the interior, we fit $a-1$ by QTCI and add back the constant term as an exact rank-one QTT. We verify contractivity over the full grid and estimate the error in the local potential phase at independent points throughout the box.

\emph{Dipole origin.} Absorption leaves a net charge in the box, making the total dipole origin dependent. We place the nuclear midpoint at $x=0$ and the nuclei at $x=\pm0.8\,a_0$. The grid points are $x_j=(j+1/2)h-L/2$. With this symmetric placement, the nuclear dipole vanishes in QuanticsKS, so electronic and total dipoles coincide. Octopus shifts the box and nuclei by $h/2$. To express the Octopus dipole relative to the nuclear midpoint, we add $(h/2)[N_{\rm e}(t)-2]$ in atomic units. This correction vanishes for a neutral molecule.

\emph{Control of the $H^1$ error in orbital rounding.} Let $\delta$ be the orbital change due to SVD rounding at fixed fitted operators. Since $0\le\mathcal L\le4I$, Eq.~\eqref{eq:method-fd8-metric} gives $\|\delta\|_{H^1}^2=\|\delta\|_h^2+\langle\delta,T\delta\rangle_h\le(1+\Lambda)\|\delta\|_h^2$, where $\Lambda=p(4)/(2h^2)$. To bound $\|\delta\|_{H^1}$ by $\varepsilon_{\rm s}$ times the grid norm of the unrounded orbital, we divide the bound on the squared error equally among the $R-1$ bonds. The relative SVD tolerance at each bond is
\begin{equation}
 \varepsilon_{\rm bond}=\frac{\varepsilon_{\rm s}}{\sqrt{(R-1)(1+\Lambda)}}.
 \label{eq:method-per-bond-tol}
\end{equation}
If any bond reaches $\chi_{\rm cut}$, we verify the discrete $H^1$ error directly using first differences. Table~\ref{tab:app-h2-params} lists the substep tolerances and all $\mathrm{H}_2$ propagation parameters.

\begin{table}[!htbp]
\caption{Propagation parameters for isolated 1D $\mathrm{H}_2$ on open grids ($R=12,\ldots,16$). Both drives use the FD8 kinetic operator, one doubly occupied spatial orbital ($M=1$, $f_1=2$), and nuclei at $\pm0.8\,a_0$ ($Z_A=1$). The Octopus reference uses Crank--Nicolson propagation with QMR~\cite{marques2003,castro2004}.}
\label{tab:app-h2-params}
\small
\renewcommand{\arraystretch}{1.04}
\begin{ruledtabular}
\begin{tabular}{@{}p{.32\linewidth}p{.29\linewidth}p{.35\linewidth}@{}}
Parameter & Weak perturbation & HHG \\
\hline
Box length $L$ & $30\,a_0$ & $188.97\,a_0$ \\
Exchange and correlation & Libxc 1D LDA (\texttt{LDA\_X\_1D\_SOFT} and \texttt{LDA\_C\_1D\_CSC}) & Spin-unpolarized EXX with $v_{\rm x}=-v_{\rm H}/2$ \\
Drive & Impulsive phase kick at $t=0$ with $\kappa=10^{-3}\,a_0^{-1}$, then no field & $\mathcal E_0=2.745$~V/\AA{} ($10^{14}~\mathrm{W/cm}^2$), $\hbar\omega_0=1.60$~eV, $T_0=2.585$~fs. Linear ramp for 10 cycles, then 20 at full amplitude. \\
Absorbing potential & None ($\Gamma=0$) & Quartic complex absorbing potential (CAP), $x_{\rm on}=0.4L$, $\Gamma_0=27.21$~eV ($1$~Ha), $|a_{\rm QTT}|\le1+64\epsilon_{\rm mach}$ \\
Propagation time $T_{\rm end}$ (fs) & $19.35$ & $77.54$ \\
$\Delta t_1,\Delta t_2$ ($10^{-4}$~fs) & $6.0472,\ 12.094$ & $6.5821,\ 13.164$ \\
Steps at $\Delta t_1,\Delta t_2$ & $32\,000,\ 16\,000$ & $117\,808,\ 58\,904$ \\
\hline
Orbital and intermediate tensor cutoffs $\chi_{\rm cut}$ & $128,\ 256$ & $64,\ 64$ \\
Field, density, and kernel tolerances & $10^{-12},\,10^{-10},\,10^{-12}$ & $5\times 10^{-9},\,5\times 10^{-9},\,10^{-9}$ \\
Maximum $\varepsilon_{\rm bond}$ for kinetic steps & $10^{-12}$ & $10^{-10}$ \\
\hline
Initial orbital preparation & \multicolumn{2}{l}{Tolerance $10^{-12}$, $\chi_{\rm cut}=128$} \\
Propagation orbital tolerance $\varepsilon_{\rm orb}$ & \multicolumn{2}{l}{$10^{-6},\,10^{-7},\,10^{-8}$} \\
Substep tolerance $\varepsilon_{\rm s}$ & \multicolumn{2}{p{.64\linewidth}@{}}{$\varepsilon_{\rm orb}$ for the kinetic step and $\varepsilon_{\rm orb}/2$ for the fitted phase and absorber, with a lower bound of $100\epsilon_{\rm mach}\sqrt{1+\Lambda}$ ($\epsilon_{\rm mach}$ is machine precision)} \\
Local phase error sampling & \multicolumn{2}{l}{One independent point in each of $\min(N,8R)$ nearly equal intervals} \\
\end{tabular}
\end{ruledtabular}
\parbox{\linewidth}{\footnotesize\raggedright For the weak perturbation, $\Delta t_1=0.025$ and $\Delta t_2=0.05$ in atomic units.}
\end{table}

\subsection{Stability of the self-consistent propagation step}
\label{app:stability-controls}

Although a unitary kinetic step preserves the norm of each orbital, two nearby orbitals can still diverge if their densities generate different potentials. For high-frequency perturbations, Table~\ref{tab:step-gains} compares the gains predicted by linearizing about the kicked orbital $\psi_0$ with those measured along fully self-consistent trajectories.

\emph{Linearized evolution.} We linearize the self-consistent step $\Phi$ at $\psi_0$, remove its global phase by multiplying by $\exp[-i\arg\langle\psi_0,\Phi(\psi_0)\rangle_h]$, and iterate the resulting map on unit perturbations orthogonal to $\psi_0$. With Pad\'e $[2/2]$, Nyquist and broadband perturbations amplify by $>10^5$ within $2.90$~fs when the potential responds to the density, whereas freezing the potential keeps the norm within $6.3\times10^{-13}$ of unity.

\emph{Self-consistent evolution.} Propagating the normalized pair $\psi_0\pm\varepsilon_{\rm pert}u$ with each trajectory's own potential and measuring the phase-aligned distance divided by $2\varepsilon_{\rm pert}$ closely reproduces the linearized amplification for Pad\'e $[2/2]$. Replacing Pad\'e $[2/2]$ with the phase-bounded propagator keeps both gains near unity ($0.998$ and $1.000$) over the full $19.35$~fs simulation.

\begin{table}[!htbp]
\caption{Full-grid gains for the weak perturbation ($R=13$, $\Delta t_2$). Linearized gains give the final norm for a unit initial perturbation. A dash denotes an unreported value.}
\label{tab:step-gains}
\footnotesize
\renewcommand{\arraystretch}{1.04}
\begin{ruledtabular}
\begin{tabular}{@{}llccc@{}}
Evolution & Kinetic propagator & Time (fs) & Nyquist & Broadband \\
\hline
Linearized & Pad\'e $[2/2]$ & $2.90$ & $1.14\times10^5$ & $1.02\times10^5$ \\
Frozen potential & Pad\'e $[2/2]$ & $2.90$ & --- & $\simeq 1^{*}$ \\
Self-consistent & Pad\'e $[2/2]$ & $2.90$ & $1.14\times10^5$ & $1.01\times10^5$ \\
Self-consistent & Phase-bounded & $2.90$ & $0.998$ & $1.000$ \\
Self-consistent & Phase-bounded & $19.35$ & $0.998$ & $1.000$ \\
\end{tabular}
\end{ruledtabular}
\parbox{\linewidth}{\footnotesize\raggedright Before projection and normalization, the Nyquist and broadband perturbations are $(-1)^jg_j$ and $g_j(\xi_j+i\eta_j)$, where $g_j=(1+0.35i)\exp[-(x_j/a_0)^2/32]$ and $\xi_j,\eta_j$ are independent standard normal samples (NumPy PCG64, seed 460). For a localized Nyquist packet centered at $2.7\,a_0$ with width $0.3\,a_0$, the linearized Pad\'e $[2/2]$ gain at $2.90$~fs was $4.14\times10^5$.\par
$^{*}$The frozen-potential broadband gain differed from unity by at most $6.3\times10^{-13}$. Paired trajectories use $\varepsilon_{\rm pert}=10^{-7}$. The maximum final squared-norm drift for the phase-bounded propagator was $1.30\times10^{-11}$ over both pairs, the unperturbed orbital, and a broadband pair at $\varepsilon_{\rm pert}=10^{-5}$.}
\end{table}

\subsection{Sensitivity of the induced dipole to time step and orbital tolerance}
\label{app:dipole-comparison}

Table~\ref{tab:dipole-contrasts} shows how the induced dipole $\delta d(t)$ varies with time step and orbital tolerance and compares QuanticsKS with Octopus at equal time steps. We use $R=13$ for the weak perturbation and $R=14$ for HHG so that converged Octopus references are available at both $\Delta t_1$ and $\Delta t_2$. At $R=15$, the Octopus QMR solver did not converge for the weak perturbation at $\Delta t_2$. In Figs.~\ref{fig:h2-weak-response}~and~\ref{fig:h2-hhg-spectra}, we therefore use the Octopus result at $\Delta t_1$ as the reference for both QuanticsKS time steps under each drive. Since $\Delta t_2=2\Delta t_1$, we compare the trajectories at every second sample of the finer time grid, including $t=0$ and the final time. For sampled dipoles $\mathbf x$ and $\mathbf y$, we compute the normalized squared-overlap infidelity $e_{\delta d}=1-|\mathbf y^\dagger\mathbf x|^2/(\|\mathbf x\|_2^2\|\mathbf y\|_2^2)$ as the squared norm of the component of $\mathbf x/\|\mathbf x\|_2$ orthogonal to $\mathbf y$ to avoid cancellation.

\begin{table}[!htbp]
\caption{Infidelity $e_{\delta d}$ between induced-dipole trajectories for the weak perturbation ($R=13$, $0$--$19.35$~fs) and HHG ($R=14$, $0$--$77.54$~fs). The first row compares propagation orbital tolerances $\varepsilon_{\rm orb}=10^{-6}$ and $10^{-8}$. All other QuanticsKS calculations use $\varepsilon_{\rm orb}=10^{-7}$.}
\label{tab:dipole-contrasts}
\centering
\begin{ruledtabular}
\begin{tabular}{llcc}
Trajectory & Reference & Weak perturbation & HHG \\
\hline
QuanticsKS ($10^{-6}$, $\Delta t_1$) & QuanticsKS ($10^{-8}$, $\Delta t_1$) & $8.51\times10^{-13}$ & $1.11\times10^{-15}$ \\
QuanticsKS ($\Delta t_2$) & QuanticsKS ($\Delta t_1$) & $3.42\times10^{-6}$ & $2.35\times10^{-10}$ \\
Octopus ($\Delta t_2$) & Octopus ($\Delta t_1$) & $4.08\times10^{-5}$ & $1.04\times10^{-4}$ \\
QuanticsKS ($\Delta t_1$) & Octopus ($\Delta t_1$) & $7.53\times10^{-6}$ & $1.16\times10^{-5}$ \\
QuanticsKS ($\Delta t_2$) & Octopus ($\Delta t_2$) & $1.205\times10^{-4}$ & $1.71\times10^{-4}$ \\
\end{tabular}
\end{ruledtabular}
\parbox{\linewidth}{\footnotesize\raggedright Sample counts at $\Delta t_1$ and $\Delta t_2$ are $32\,001$ and $16\,001$ for the weak perturbation and $117\,809$ and $58\,905$ for HHG.}
\end{table}

For both drives, halving $\Delta t$ changes the QuanticsKS dipole by several orders of magnitude more than tightening $\varepsilon_{\rm orb}$ by a factor of 100 at $\Delta t_1$, and reduces the QuanticsKS--Octopus infidelity by $\approx15$--$16\times$, consistent with $O(\Delta t^2)$ dipole differences entering the squared-overlap infidelity at fourth order.

\subsection{Choice of the Octopus reference propagator}
\label{app:octopus-solvers}

To choose a reference for the open-boundary FD8 calculations, we compared the 15 combinations of propagation method and solver in Table~\ref{tab:app-octopus-solvers}(a) using Octopus~16.4~\cite{marques2003,castro2004,octopus2020}. For each grid and drive, all calculations started from the same equilibrium orbital. We limited each short calculation to 45~s on one core of an Intel Core Ultra 9 285H and obtained the full trajectories on the Xeon Gold 6330 cluster.

The explicit RK4, fourth-order Taylor, and fourth-order commutator-free Magnus schemes diverged by step 10. The absorbing potential makes the Hamiltonian non-Hermitian, which precludes the Chebyshev expansion used by Octopus. Even without absorption, the Chebyshev calculation stopped before completing the first step. The SPARSKIT solvers were unavailable. For HHG, a Lanczos tolerance of $10^{-5}$ gave large dipole errors. Tightening the tolerance to $10^{-10}$ restored agreement on the coarser grids. At a Lanczos tolerance of $10^{-10}$, both AETRS and the exponential midpoint method took $7$--$15$ times as long per step as Crank--Nicolson on the two finest HHG grids. Neither completed all 40 steps within 45~s. For the weak perturbation, the exponential midpoint method with Lanczos was faster than Crank--Nicolson only on the coarsest grid at $\Delta t_1$. On finer grids, Lanczos reached its limit of 200 iterations.

We therefore used Crank--Nicolson with QMR as the reference method. We included a trajectory only if QMR converged without warnings at every step over the full propagation interval. As noted in Table~\ref{tab:app-octopus-solvers}, no such reference was available for the weak perturbation at $R=15$ with $\Delta t_2$ or at $R=16$ with either time step.

\begin{table}[!htbp]
\caption{Octopus~16.4 propagators on one logical core of an Intel Core Ultra 9 285H (45~s per short run). In (b), we average positive step times after initialization. A fraction $k/n$ indicates partial completion of the $n=40$ HHG or $n=25$ weak-perturbation steps ($k$ completed). Asterisks mark convergence warnings, and dashes indicate omitted runs. Other values in parentheses give relative root-mean-square HHG dipole differences from the full Crank--Nicolson trajectory at common sample times. Here $\lambda_{\max}$ is the kinetic spectral radius.}
\label{tab:app-octopus-solvers}
\renewcommand{\arraystretch}{1.06}
\begin{ruledtabular}
{\footnotesize\setlength{\tabcolsep}{4pt}
\begin{tabular}{@{}lll@{}}
\multicolumn{3}{@{}l}{\textbf{(a) Propagator comparison at $R=12,14$ (up to 100 steps)}} \\
\hline
Propagation method (Octopus notation) & HHG ($\Delta t_1$) & Weak perturbation ($\Delta t_2$) \\
\hline
Taylor-4 (ETRS, AETRS, exponential midpoint) or explicit RK4 & Divergence at step 10 & Divergence at step 10 \\
Fourth-order commutator-free Magnus with Lanczos & Divergence by step 10 & Divergence by step 10 \\
AETRS with Chebyshev expansion & Incompatible with CAP & No steps completed \\
Crank--Nicolson, RK2 or RK4 with SPARSKIT & Unavailable & Unavailable \\
Lanczos ($10^{-5}$) with AETRS, ETRS, CAETRS, midpoint or Magnus & $13.5\%$--$100\%$ dipole error & Up to 200 iterations \\
Crank--Nicolson with QMR & 100/100 on both grids & 100/100 and 53/100 \\
\end{tabular}}
\end{ruledtabular}
\vspace{4pt}
\begin{ruledtabular}
{\footnotesize\setlength{\tabcolsep}{3pt}
\begin{tabular}{@{}lcrcccc@{}}
\multicolumn{7}{@{}l}{\textbf{(b) Mean time per step (s) for $R=12$--$16$}} \\
\hline
\rule{0pt}{2.35em}Drive & $R$ & $\lambda_{\max}\Delta t/\hbar$ & Crank--Nicolson & \shortstack{AETRS + Lanczos\\($10^{-5}$)} & \shortstack{AETRS + Lanczos\\($10^{-10}$)} & \shortstack{Exponential midpoint\\+ Lanczos$^{\mathrm{a}}$} \\
\hline
HHG $\Delta t_1$ & $12$ & $41.6$ & $0.0032$ & $0.0013$ ($337\%$) & $0.0056$ ($8.6\times 10^{-5}$) & $0.0096$ ($8.4\times 10^{-5}$) \\
HHG $\Delta t_1$ & $13$ & $166$ & $0.0111$ & $0.0028$ ($50.7\%$) & $0.090$ ($8.1\times 10^{-5}$) & $0.082$ ($8.4\times 10^{-5}$) \\
HHG $\Delta t_1$ & $14$ & $665$ & $0.0314$ & $0.0063$ ($73.2\%$) & $0.276$ ($8.4\times 10^{-5}$) & $0.227$ ($8.3\times 10^{-5}$) \\
HHG $\Delta t_1$ & $15$ & $2.66\times 10^3$ & $0.126$ & $0.0139$ ($88.6\%$) & $1.30$ (28/40) & $1.89$ (20/40$^{*}$) \\
HHG $\Delta t_1$ & $16$ & $1.06\times 10^4$ & $0.547$ & $0.0313$ ($97.4\%$) & $3.92$ (8/40) & $3.85$ (9/40) \\
\hline
Weak $\Delta t_1$ & $12$ & $1.52\times 10^3$ & $0.056$ & $0.076$ & --- & $0.042$ \\
Weak $\Delta t_1$ & $13$ & $6.06\times 10^3$ & $0.164$ & $0.368$ & --- & $0.244$ \\
Weak $\Delta t_1$ & $14$ & $2.42\times 10^4$ & $0.606$ & $1.75$ (24/25$^{*}$) & --- & $1.64$ (24/25$^{*}$) \\
Weak $\Delta t_1$ & $15$ & $9.70\times 10^4$ & $2.86$ (13/25) & $3.38$ (11/25$^{*}$) & --- & $2.33$ (16/25$^{*}$) \\
Weak $\Delta t_1$ & $16$ & $3.88\times 10^5$ & $7.73$ (5/25$^{*}$) & $4.74$ (8/25$^{*}$) & --- & $2.83$ (13/25$^{*}$) \\
\hline
Weak $\Delta t_2$ & $12$ & $3.03\times 10^3$ & $0.119$ & $0.202$ & --- & --- \\
Weak $\Delta t_2$ & $13$ & $1.21\times 10^4$ & $0.376$ & $1.47^{*}$ & --- & --- \\
Weak $\Delta t_2$ & $14$ & $4.85\times 10^4$ & $1.17$ & $2.98$ (12/25$^{*}$) & --- & --- \\
Weak $\Delta t_2$ & $15$ & $1.94\times 10^5$ & $3.80$ (10/25$^{*}$) & $4.36$ (8/25$^{*}$) & --- & --- \\
Weak $\Delta t_2$ & $16$ & $7.76\times 10^5$ & $7.78$ (4/25$^{*}$) & $5.21$ (7/25$^{*}$) & --- & --- \\
\end{tabular}}
\end{ruledtabular}
\parbox{\linewidth}{\footnotesize\raggedright $^{\mathrm{a}}$The exponential midpoint method used Lanczos tolerances of $10^{-10}$ for HHG and $10^{-5}$ for the weak perturbation at $\Delta t_1$. For the weak perturbation at $R=13$ and $\Delta t_2$, AETRS with Lanczos completed 25 steps with 5 convergence warnings. For the full weak-perturbation trajectories, no converged reference was available at $R=15$ ($\Delta t_2$) or $R=16$ (either step).}
\end{table}

\end{document}